\documentclass[letterpaper,twocolumn,10pt]{article}
\usepackage{usenix2019_v3}
\newif\ifanon
\anonfalse

\usepackage{amsmath}
\usepackage{amssymb}
\usepackage{amsthm}
\usepackage{mathtools}
\usepackage{array}
\usepackage{booktabs}
\usepackage{graphicx}
\usepackage{multirow}
\usepackage{xspace}
\usepackage{xcolor}
\usepackage{enumitem}
\usepackage{algorithm}
\usepackage{algpseudocode}
\usepackage{pgfplots}
\usepackage{placeins}
\usetikzlibrary{positioning,arrows.meta,fit,calc,backgrounds,patterns}
\pgfplotsset{compat=1.18}
\graphicspath{{img/}}

\newtheorem{proposition}{Proposition}

\definecolor{seamInk}{HTML}{3C5488}   %
\definecolor{seamLed}{HTML}{00A087}   %
\definecolor{seamAcc}{HTML}{E64B35}   %
\definecolor{seamGray}{HTML}{8A8F96}
\definecolor{seamSky}{HTML}{4DBBD5}
\tikzset{
  bio/person/.pic={
    \path[fill=biocol,draw=biocol!70!black] (-14,0) -- (-14,13)
      .. controls (-14,24) and (14,24) .. (14,13) -- (14,0) -- cycle;
    \path[fill=biocol,draw=biocol!70!black] (0,34) circle (11);
  },
  bio/lock/.pic={
    \draw[white,line width=1.1pt] (-6,1) -- (-6,8)
      arc[start angle=180,end angle=0,radius=6] -- (6,1);
    \path[fill=white,rounded corners=0.4pt] (-10,-12) rectangle (10,3);
    \fill[biocol] (0,-3) circle (2.3);
    \draw[biocol,line width=0.6pt] (0,-3) -- (0,-8);
  },
  bio/block/.pic={
    \path[fill=seamLed!70,draw=seamLed!75!black] (8,9)--(66,2)--(91,16)--(33,24)--cycle;
    \path[fill=seamLed,draw=seamLed!75!black] (8,9)--(66,2)--(66,-25)--(8,-18)--cycle;
    \path[fill=seamLed!70!black,draw=seamLed!75!black] (66,2)--(91,16)--(91,-11)--(66,-25)--cycle;
  },
  bio/facecapture/.pic={
    \colorlet{biocol}{seamInk}
    \begin{scope}[shift={(50,10)},scale=1.5]\pic{bio/person};\end{scope}
    \draw[seamAcc,line width=1.6pt,rounded corners=0.7pt]
      (23,85)--(12,85)--(12,73) (77,85)--(88,85)--(88,73)
      (12,32)--(12,20)--(23,20) (77,20)--(88,20)--(88,32);
  },
  bio/es/.pic={
    \path[fill=seamAcc!80!black,draw=seamAcc!60!black] (24,8)--(75,8)--(84,15)--(33,15)--cycle;
    \path[fill=seamAcc!70,draw=seamAcc!65!black] (24,8)--(24,13)--(75,13)--(75,8)--cycle;
    \fill[seamAcc!80!black] (43,14) rectangle (62,28);
    \path[fill=seamAcc!75!black,draw=seamAcc!60!black,rounded corners=1pt]
      (34,26) rectangle (75,95);
    \path[fill=seamAcc,draw=seamAcc!60!black,rounded corners=1pt]
      (28,23) rectangle (69,92);
    \draw[white!85!seamAcc,line width=0.65pt] (32,89)--(65,89);
    \fill[white] (48.5,73) circle (12);
    \fill[seamInk] (48.5,73) circle (9);
    \fill[seamInk!55] (48.5,73) circle (5);
    \fill[white!80!seamInk] (46,76) circle (2);
    \path[fill=seamInk,rounded corners=0.5pt] (34,32) rectangle (63,55);
    \begin{scope}[shift={(48.5,35)},scale=0.38]
      \colorlet{biocol}{white}\pic{bio/person};
    \end{scope}
  },
  bio/afe/.pic={
    \path[fill=seamAcc!75!black,draw=seamAcc!60!black,rounded corners=2pt]
      (22,17) rectangle (89,84);
    \path[fill=seamAcc,draw=seamAcc!65!black,rounded corners=2pt]
      (12,12) rectangle (79,79);
    \draw[seamAcc!45!white,line width=0.7pt] (20,75)--(68,75);
    \fill[white] (38,41) circle (19);
    \fill[seamInk] (38,41) circle (15);
    \draw[seamInk!40,line width=0.7pt] (38,41) circle (9);
    \fill[white!75!seamInk] (34,46) circle (3.5);
    \draw[fill=seamAcc,draw=seamAcc!55!black] (78,79) circle (19);
    \fill[seamInk] (78,79) circle (15);
    \begin{scope}[shift={(78,79)},scale=0.75]
      \colorlet{biocol}{seamInk}\pic{bio/lock};
    \end{scope}
  },
  bio/host/.pic={
    \path[fill=seamInk!70!black,draw=seamInk,rounded corners=1.8pt]
      (26,6) rectangle (77,94);
    \path[fill=seamInk,draw=seamInk!70!black,rounded corners=1.8pt]
      (20,9) rectangle (71,97);
    \path[fill=white,rounded corners=0.8pt] (25,20) rectangle (66,85);
    \draw[white!50!seamInk,line width=0.6pt,line cap=round] (39,91)--(51,91);
    \foreach \y/\w in {68/26,53/22,38/17}
      \path[fill=seamInk!65,rounded corners=0.5pt] (32,\y) rectangle ++(\w,5);
    \draw[fill=seamInk,draw=seamInk!70!black] (75,24) circle (21);
    \begin{scope}[shift={(75,24)}]
      \foreach \a in {0,45,...,315}
        \path[fill=white,rotate=\a] (-3,10) rectangle (3,16);
      \fill[white] (0,0) circle (12);
      \fill[seamInk] (0,0) circle (6);
    \end{scope}
  },
  bio/compute/.pic={
    \foreach \y in {9,35,61}{
      \path[fill=seamInk!60,draw=seamInk!75!black] (12,\y+17)--(65,\y+11)--(89,\y+22)--(36,\y+28)--cycle;
      \path[fill=seamInk!85!black,draw=seamInk!75!black] (65,\y-7)--(89,\y+4)--(89,\y+22)--(65,\y+11)--cycle;
      \path[fill=seamInk,draw=seamInk!75!black,rounded corners=0.5pt]
        (12,\y-1)--(65,\y-7)--(65,\y+11)--(12,\y+17)--cycle;
      \fill[white] (22,\y+7) circle (2.7);
    }
  },
  bio/committee/.pic={
    \colorlet{biocol}{seamGray}
    \pic at (20,38) {bio/person};
    \pic at (50,43) {bio/person};
    \pic at (80,38) {bio/person};
    \draw[fill=seamGray,draw=seamGray!65!black,line width=0.6pt] (50,29) circle (25);
    \draw[seamGray!45!white,line width=0.5pt] (50,29) circle (22);
    \begin{scope}[shift={(50,29)},rotate=-43]
      \draw[white,line width=1.7pt] (0,9) circle (6);
      \path[fill=white] (-3,3)--(3,3)--(3,-15)--(-7,-15)--(-7,-10)--(-3,-10)--cycle;
    \end{scope}
  },
  bio/source/.pic={
    \begin{scope}[shift={(0,29)}]\pic{bio/block};\end{scope}
    \path[fill=seamLed!65!black] (25,42)--(62,38)--(75,44)--(39,48)--cycle;
    \path[fill=seamLed!75!black,draw=seamLed!65!black]
      (35,42)--(74,46)--(74,82)--(60,98)--(35,98)--cycle;
    \path[fill=white,draw=seamLed,line width=0.9pt,line join=round]
      (29,40)--(68,44)--(68,80)--(54,94)--(29,94)--cycle;
    \path[fill=seamLed!25,draw=seamLed,line width=0.6pt] (54,94)--(54,80)--(68,80)--cycle;
    \foreach \y/\w in {73/23,63/23,53/16}
      \draw[seamLed,line width=1pt,line cap=round] (36,\y)--++(\w,0);
  },
  bio/gateway/.pic={
    \begin{scope}[shift={(0,29)},xscale=0.85]\pic{bio/block};\end{scope}
    \path[fill=seamLed!70!black,draw=seamLed!65!black] (28,41)--(42,43)--(42,77)--(28,75)--cycle;
    \path[fill=seamLed,draw=seamLed!65!black] (19,42)--(32,40)--(32,76)--(19,78)--cycle;
    \begin{scope}[shift={(34,55)},rotate=31]
      \path[fill=seamLed,draw=seamLed!65!black,rounded corners=0.6pt] (0,-4) rectangle (68,6);
      \foreach \x in {13,31,49}\fill[white] (\x,-2) rectangle ++(8,6);
    \end{scope}
    \draw[fill=seamLed,draw=seamLed!65!black,line width=0.6pt] (26,80) circle (16);
    \draw[white,line width=1.5pt,line cap=round,line join=round] (18,80)--(24,74)--(35,87);
  },
}

\newcommand{\system}{\textsc{Seam}\xspace}

\newcommand{\Description}[1]{}

\newif\ifshowrevisions
\showrevisionsfalse
\definecolor{revisionBlue}{HTML}{0049CC}
\DeclareRobustCommand{\rev}[1]{\ifshowrevisions{\color{revisionBlue}#1}\else#1\fi}
\newif\ifshowharmrevisions
\showharmrevisionsfalse
\DeclareRobustCommand{\harmrev}[1]{\ifshowharmrevisions{\color{revisionBlue}#1}\else\rev{#1}\fi}
\newif\ifshowcompactrevisions
\showcompactrevisionsfalse
\DeclareRobustCommand{\compactrev}[1]{\ifshowcompactrevisions{\color{revisionBlue}\hypersetup{linkcolor=revisionBlue}#1}\else\rev{#1}\fi}
\newcommand{\Hs}[1]{\mathbf{H}_{#1}}             %
\newcommand{\Href}[1]{\widehat{\mathbf{H}}_{#1}} %
\newcommand{\Es}[1]{\mathbf{E}_{#1}}             %
\newcommand{\mroot}[1]{r_{#1}}                   %
\newcommand{\ledger}{\mathcal{L}}
\newcommand{\alg}[1]{\mathsf{#1}}

\hypersetup{pdftitle={What Verifiers Miss and What They Must Tolerate in Sharded LLM Inference}}

\begin{document}

\date{}
\title{\Large\bf What Verifiers Miss and What They Must Tolerate
in Sharded LLM Inference}
\ifanon
\author{{\rm Anonymous Submission}}
\else
\author{
{\rm Wenxin Xu\textsuperscript{1}, Taotao Wang\textsuperscript{1}\setcounter{footnote}{1}\thanks{Corresponding author: ttwang@szu.edu.cn.}, Weizhi Meng\textsuperscript{2}, Bin Cao\textsuperscript{3}, Xiaoxiao Wu\textsuperscript{1}}\\
\textsuperscript{1}Shenzhen University,
\textsuperscript{2}Lancaster University,
\textsuperscript{3}Beijing University of Posts and Telecommunications
}
\fi
\maketitle

\begin{abstract}
In pipeline-sharded LLM inference, a verifier can replay an untrusted
provider's segment, but even honest devices rarely produce identical
activations, so the verifier must tolerate numerical differences. We
identify two places where a provider
can hide a harmful change: what the verifier does not measure and what it
must tolerate. First, verification through low-dimensional linear projections
leaves a blind subspace in which changes are invisible to any rule that
compares the projections. A provider that knows the measured directions can
exploit this blindness exactly. We show that even when coordinates are
sampled only after the provider commits its output, sparse changes evade the
check and harm the output on 232--258 of 260 prompts on Qwen3-8B.
Second, comparing the full activation eliminates the blind subspace but
must still accommodate numerical differences between honest devices. We
derive a first-order bound that explains how computational precision
determines the room these differences leave for harmful changes. We
calibrate a harm threshold on honest logit differences. On Qwen3-8B, our
attack passes the full check and exceeds this threshold on 209 of 260
prompts with both devices in BF16, but on none with both in FP32. Across all three models tested in FP32, the largest shift achieved by
our joint attack remains below 1/60 of the threshold.
These findings lead to \system, an audit protocol in which providers compute
in FP32 and commit to their outputs before requests are randomly selected
for audit. For each selected request, the verifier replays every segment in
FP32 from its recorded input and compares the full activation.
\rev{A verifier cannot detect what it does not measure, and it cannot
reject every difference it does measure.}
\end{abstract}

\section{Introduction}
\label{sec:intro}

Idle laptops and gaming GPUs can share the computation needed to serve a
large language model (LLM) even when the model weights exceed the GPU memory
available on any one
device~\cite{hu2022pipeedge,zhao2024hetegen,li2024tpillm}. For example,
the collaborative inference projects Petals~\cite{borzunov2023petals} and
EXO~\cite{exo_github} use \emph{pipeline sharding} to split an LLM into
segments of consecutive layers. Each device runs its assigned segment and
passes the resulting activation to the next device. Only the weights of
that segment need to reside in dedicated GPU memory or in unified memory
shared with the CPU. When the devices belong to different providers,
however, a provider may use a cheaper model or a lower precision to save
work~\cite{ong2025toploc}, or alter the activation to influence which
tokens the model generates~\cite{rimsky2024steering}. The requester
therefore needs a way to check that each provider ran its segment as
specified.

\begin{figure*}[t]
    \centering
    \begingroup
\colorlet{navyC}{seamInk!74!black}
\colorlet{blueC}{seamInk!78!cyan}
\colorlet{skyC}{blueC!42}
\colorlet{iceC}{blueC!10}
\colorlet{orangeC}{seamAcc!91!red}
\colorlet{rustC}{seamAcc!74!black}
\begin{tikzpicture}[x=1cm,y=1cm,line cap=round,line join=round,
 every node/.style={inner sep=0pt,outer sep=0pt,font=\small,text=navyC,
 execute at begin node={\hyphenpenalty=10000\exhyphenpenalty=10000}},
 labelC/.style={font=\footnotesize,align=left},
 ghostC/.style={draw=blueC!64,line width=.66pt,dash pattern=on 1.4pt off 1.35pt},
 leadC/.style={draw=seamLed,line width=.5pt},
 dotC/.pic={\filldraw[fill=blueC,draw=white,line width=.62pt] (0,0) circle(.085);},
 deltaC/.pic={\filldraw[fill=orangeC,draw=white,line width=.76pt] (0,.143)--(.143,0)--(0,-.143)--(-.143,0)--cycle;},
 packetC/.pic={
   \foreach \j in {0,1,2}{\foreach \i in {0,...,3}{
   \pgfmathtruncatemacro{\mix}{35+mod(23*\i+39*\j+17*\i*\j,65)}
   \fill[blueC!\mix,rounded corners=.28pt] (-.36+\i*.18,-.25+\j*.18) rectangle ++(.154,.154);}}
 }]
\path[fill=white] (0,0) rectangle (17.4,6.28);

\begin{scope}
 \clip (.05,1.27)--(.05,3.20)--(4.73,5.50)--(10.24,2.78)--(10.24,1.91)--(6.7,.15)--(3.2,.15)--cycle;
 \fill[blueC!4] (0,0) rectangle (10.3,5.6);
 \foreach \i in {-10,...,10}{
   \draw[blueC!14,line width=.26pt] ({max(0,-\i)},{max(0,.5*\i)})--({min(10.3,11-\i)},{min(5.5,5.15+.5*\i)});
   \draw[blueC!14,line width=.26pt] ({max(0,-\i)},{5.5-max(0,.5*\i)})--({min(10.3,11-\i)},{5.5-min(5.5,5.15+.5*\i)});
 }
\end{scope}
\begin{scope}[draw=blueC!24,line width=.39pt]
 \foreach \b in {0,.105}{
 \draw (2.37,1.60+\b)--(3.04,1.935+\b)--(3.70,1.605+\b)--(4.22,1.865+\b);
 \fill[blueC!36] (4.22,1.865+\b) circle(.034);
 \draw (6.65,1.49+\b)--(5.72,1.955+\b)--(5.72,2.29+\b)--(5.07,2.615+\b);
 \fill[blueC!36] (5.07,2.615+\b) circle(.034);
 }
 \draw (4.30,3.54)--(4.30,2.85)--(3.73,2.565);
 \fill[blueC!36] (3.73,2.565) circle(.034);
 \draw (6.18,1.19)--(5.35,1.605)--(4.68,1.27);
 \fill[blueC!36] (4.68,1.27) circle(.034);
\end{scope}
\fill[seamInk!11] (.19,1.51)--(1.84,.74)--(2.93,1.28)--(1.13,1.99)--cycle;
\fill[seamInk!11] (3.56,3.62)--(4.89,2.94)--(5.83,3.40)--(4.52,4.02)--cycle;
\fill[seamInk!11] (5.93,1.12)--(6.62,.77)--(8.69,1.83)--(8.03,2.19)--cycle;
\foreach \dy in {-.11,.11}{
 \draw[blueC!42,line width=.58pt] (2.36,2.51+\dy)--(4.56,3.61+\dy);
 \draw[blueC!42,line width=.58pt] (4.66,3.81+\dy)--(7.46,2.41+\dy);
}
\draw[blueC,line width=1.2pt,-{Stealth[length=5pt,width=5.6pt]}] (2.36,2.51)--(3.97,3.315);
\draw[blueC,line width=1.2pt,-{Stealth[length=5pt,width=5.6pt]}] (5.10,3.59)--(6.82,2.73);
\begin{scope}[shift={(1.35,1.52)},scale=.90]
 \path[fill=navyC,draw=navyC,line width=.62pt] (-1.36,.19)--(.35,-.60)--(1.45,-.04)--(1.45,-.15)--(.35,-.72)--(-1.36,.07)--cycle;
 \path[fill=skyC,draw=navyC,line width=.63pt] (-1.36,.19)--(-.25,.75)--(1.45,-.04)--(.35,-.60)--cycle;
 \path[fill=seamInk!15] (-1.35,.18)--(-.29,.71)--(1.39,-.05)--(.35,-.58)--cycle;
 \begin{scope}[shift={(-1.36,.19)},cm={.855,-.395,1.10,.56,(0,0)}]
   \foreach \i in {0,1,...,9}{\foreach \j in {0,1,2,3}{
   \path[fill=navyC!95,rounded corners=.12pt] (.12+\i*.178,.37+\j*.135) rectangle ++(.145,.107);}}
   \path[fill=seamInk!20,draw=seamInk!70,line width=.35pt] (.71,.057) rectangle (1.3,.268);
 \end{scope}
 \begin{scope}[shift={(-.25,.75)},cm={.855,-.395,-.085,1,(0,0)}]
   \path[fill=blueC!68,draw=navyC,line width=.6pt,rounded corners=1.3pt] (.055,.04) rectangle (2.055,1.46);
   \path[fill=navyC,rounded corners=1.3pt] (0,0) rectangle (2,1.43);
   \fill[iceC!45] (.09,.12) rectangle (1.91,1.33);
   \fill[blueC!22] (.09,1.16) rectangle (1.91,1.33);
   \foreach \x in {.18,.28,.38}{\fill[navyC] (\x,1.244) circle (.028);}
   \foreach \x/\y/\z in {.38/.42/.64,.38/.84/.64,.38/.42/1,.38/.84/.28,.38/.42/.28,.38/.84/1}{
   \draw[blueC!57,line width=.36pt] (\x,\y)--(1,\z)--(1.6,\y);}
   \foreach \x/\y in {.38/.42,.38/.84,1/.28,1/.64,1/1,1.6/.42,1.6/.84}{\fill[blueC] (\x,\y) circle(.075);}
 \end{scope}
\end{scope}
\begin{scope}[shift={(4.68,3.52)},line width=.62pt]
 \foreach \h in {0,.43,.86}{
 \begin{scope}[shift={(0,\h)}]
 \path[draw=navyC,fill=skyC] (-.99,.17)--(-.21,.56)--(.99,-.04)--(.21,-.43)--cycle;
 \path[draw=navyC,fill=seamInk] (-.99,.17)--(.21,-.43)--(.21,-.06)--(-.99,.54)--cycle;
 \path[draw=navyC,fill=navyC] (.21,-.43)--(.99,-.04)--(.99,.33)--(.21,-.06)--cycle;
 \path[draw=navyC,fill=blueC!22] (-.99,.54)--(-.21,.93)--(.99,.33)--(.21,-.06)--cycle;
 \begin{scope}[shift={(-.99,.17)},x={(1cm,-.5cm)}]
 \fill[iceC] (.15,.18) circle (.059);
 \fill[skyC] (.31,.18) circle (.036);
 \foreach \i in {0,...,5}{\draw[seamInk!28,line width=.78pt] (.67+.077*\i,.094)--++(0,.17);}
 \end{scope}
 \foreach \i in {0,...,4}{\draw[skyC!84,line width=.39pt] (.31+.12*\i,-.192+.060*\i)--++(.055,.0275);}
 \end{scope}}
 \begin{scope}[shift={(0,1.287)},x={(1cm,-.5cm)},y={(1cm,.5cm)}]
 \foreach \i in {-.28,-.14,0,.14,.28}{\draw[seamInk!70,line width=.7pt] (\i,-.19)--++(0,.38);}
 \end{scope}
\end{scope}
\foreach \x in {3.14,6.10}{
 \begin{scope}[shift={(\x,2.90)},scale=.84]
 \path[fill=white,draw=skyC,line width=.5pt,rounded corners=1pt] (-.43,-.33) rectangle (.423,.34);
 \pic[transform shape] {packetC};
 \end{scope}}
\node at (3.14,3.51) {\(\Hs{1}\)};
\node at (6.10,3.51) {\(\Hs{2}\)};
\begin{scope}[shift={(1.54,4.56)}]
 \path[draw=seamInk,fill=iceC!70,line width=.75pt,rounded corners=2pt] (-.81,-.38) rectangle (.81,.38);
 \path[fill=iceC!70,draw=seamInk,line width=.75pt] (-.33,-.38)--(-.36,-.94)--(-.03,-.38);
 \node at (0,0) {Prompt};
\end{scope}

\begin{scope}[shift={(7.36,1.43)},xscale=-1,scale=.89,line width=.58pt]
 \path[fill=seamInk!25,draw=navyC] (-1.28,.55)--(-.76,.81)--(1.44,-.29)--(.92,-.55)--cycle;
 \path[fill=navyC] (.92,-.55)--(1.44,-.29)--(1.44,.96)--(.92,.70)--cycle;
 \path[draw=navyC,fill=skyC] (-1.28,1.8)--(-.76,2.06)--(1.44,.96)--(.92,.70)--cycle;
 \foreach \k in {0,...,8}{\draw[navyC,line width=.76pt] (-.77+\k*.16,1.715-\k*.08)--++(.23,.115);}
 \foreach \k in {0,...,5}{\draw[skyC,line width=.6pt] (1.02,-.34+\k*.108)--++(.32,.16);}
 \draw[seamInk!25,line width=1pt] (1.04,.57)--(1.31,.705);
 \begin{scope}[shift={(-1.28,.55)},cm={1,-.5,0,1,(0,0)}]
   \foreach \i in {0,...,14}{\fill[seamLed] (.27+\i*.104,-.144) rectangle ++(.083,.17);}
   \path[fill=seamInk,draw=navyC,rounded corners=1pt] (0,0) rectangle (2.20,1.25);
   \path[fill=navyC,rounded corners=1.5pt] (.08,.09) rectangle (2.12,1.16);
   \draw[navyC,line width=1.25pt] (-.13,1.33)--(-.02,1.33)--(-.02,-.12);
   \foreach \x in {.61,1.59}{
    \begin{scope}[shift={(\x,.625)}]
     \path[draw=blueC!26,fill=navyC!73!black,line width=.46pt] (0,0) circle(.441);
     \foreach \a in {0,45,...,315}{\path[rotate=\a,fill=seamInk!26] (0,.05) ..controls(-.12,.21) and (-.114,.33)..(-.04,.39) arc[start angle=96,end angle=68,radius=.39] ..controls(.03,.27) and (.14,.17)..(.07,.04)--cycle;}
     \filldraw[fill=seamInk,draw=white,line width=.5pt] (0,0) circle(.101);
    \end{scope}}
 \end{scope}
\end{scope}
\node at (1.52,.53){Provider \(P_1\)};
\node at (4.68,5.77){Provider \(P_2\)};
\node at (7.26,.55){Provider \(P_3\)};
\draw[blueC,line width=1.2pt,-{Stealth[length=5pt,width=5pt]}] (8.63,2.215)--(9.48,2.65)--(9.48,2.88);
\shade[left color=orangeC!10,right color=orangeC!2]
 (9.74,3.59)--(10.88,5.92)--(10.88,.395)--cycle;
\begin{scope}[shift={(9.48,3.55)},cm={1.49,.46,0,1.49,(0,0)}]
 \path[fill=blueC!20,draw=blueC,line width=.55pt,rounded corners=1pt] (-.46,-.368) rectangle (.408,.316);
 \path[fill=white,draw=blueC,line width=.55pt,rounded corners=1pt] (-.426,-.34) rectangle (.423,.34);
 \pic[transform shape] {packetC};
 \fill[orangeC,rounded corners=.32pt] (0,-.07) rectangle ++(.154,.154);
\end{scope}
\node[anchor=east] at (8.71,4.01){Altered \(\Hs{3}\)};
\draw[orangeC,line width=1pt,-{Stealth[length=4.2pt,width=4.2pt]}] (9.48,4.24)--(9.48,4.64);
\begin{scope}[shift={(9.48,5.16)}]
 \draw[seamInk!50,line width=.62pt] (-.68,-.35)--(.68,-.35);
 \foreach \x/\y/\z in {-.55/.16/-.03,-.26/.43/.18,.03/.10/.4,.32/-.14/-.16}{
 \fill[blueC] (\x,-.33) rectangle ++(.105,\y+.33);
 \fill[orangeC] (\x+.115,-.33) rectangle ++(.105,\z+.33);}
 \node at (0,.76){Logit shift};
\end{scope}

\foreach \y in {5.92,.395}{
 \draw[rustC!54,dash pattern=on 2pt off 1.45pt,line width=.60pt] (9.74,3.59)--(10.88,\y);
}
\begin{scope}[shift={(11.05,3.78)}]
 \node[anchor=west,font=\small\bfseries] at (0,2.13) {Blind subspace};
 \path[fill=blueC!9] (3.02,0) rectangle (3.28,2.21);
 \draw[ghostC] (3.15,0)--(3.15,2.21);
 \draw[navyC,line width=.68pt,-{Stealth[length=4.5pt]}] (0,0)--(6.12,0);
 \draw[orangeC,line width=1.16pt,-{Stealth[length=4.2pt,width=3.9pt]}] (3.15,.59)--(3.15,1.38);
 \node[anchor=east,text=rustC,labelC] at (2.90,1.52) {Altered residual};
 \node[anchor=east,labelC] at (2.90,.59) {Honest residual};
 \pic at (3.15,.59) {dotC};
 \pic at (3.15,1.52) {deltaC};
 \node[text=rustC] at (3.45,1.02) {\(\boldsymbol{\Delta}\)};
 \fill[navyC] (3.087,-.063) rectangle (3.213,.063);
 \draw[leadC] (3.28,.095)--(3.72,.54)--(3.89,.54);
 \node[anchor=west,labelC] at (3.99,.54) {Same projection};
 \node[anchor=east,labelC] at (6.05,-.28){Measured direction};
\end{scope}
\begin{scope}[shift={(11.05,1.51)}]
 \node[anchor=west,font=\small\bfseries] at (0,1.20) {Honest drift};
 \foreach \cx/\rad/\fprecision/\decision in {1.42/.865/BF16/accepts,4.62/.386/FP32/rejects}{
  \begin{scope}[shift={(\cx,0)}]
    \filldraw[draw=blueC,fill=blueC!10,line width=.78pt] (0,0) circle(\rad);
    \foreach \x/\y in {-.63/.12,-.50/-.43,-.41/.48,-.375/.055,-.28/-.26,-.16/.30,-.1/-.64,-.045/.010,.195/-.18,.14/.67,.24/.36,.31/-.51,.52/-.055,.63/-.29,-.72/-.19}{
      \fill[blueC!80] (\x*\rad,\y*\rad) circle(.038);}
    \pic at (.525,.335) {deltaC};
    \node at (0,-1.175){\fprecision\ \decision};
  \end{scope}
 }
 \node[labelC] at (3.215,.94) {Tolerance};
 \draw[leadC] (1.42,0) ++(40:.865)--(2.38,.94)--(2.505,.94);
 \draw[leadC] (4.62,0) ++(138:.386)--(4.05,.94)--(3.925,.94);
\end{scope}
\end{tikzpicture}
\endgroup
    \caption{Where a perturbation can hide in pipeline-sharded LLM inference
    (schematic). Provider \(P_3\) alters \(\Hs{3}\) and shifts the output
    logits. The residual is the difference between the submitted and replayed
    activations. Above, a perturbation \(\boldsymbol{\Delta}\) in the blind
    subspace leaves the projection unchanged. Below, greater honest drift
    (blue dots) widens the BF16 tolerance. The altered residual (diamond)
    lies inside the BF16 acceptance region and outside the FP32 region.}
    \label{fig:seam-overview}
    \Description{Three providers pass activations through a sharded model.
    The honest and altered residuals project to the same point.
    The orange diamonds have the same offset from their respective centers.
    One lies inside the larger BF16 circle and the other outside the
    smaller FP32 circle.}
\end{figure*}
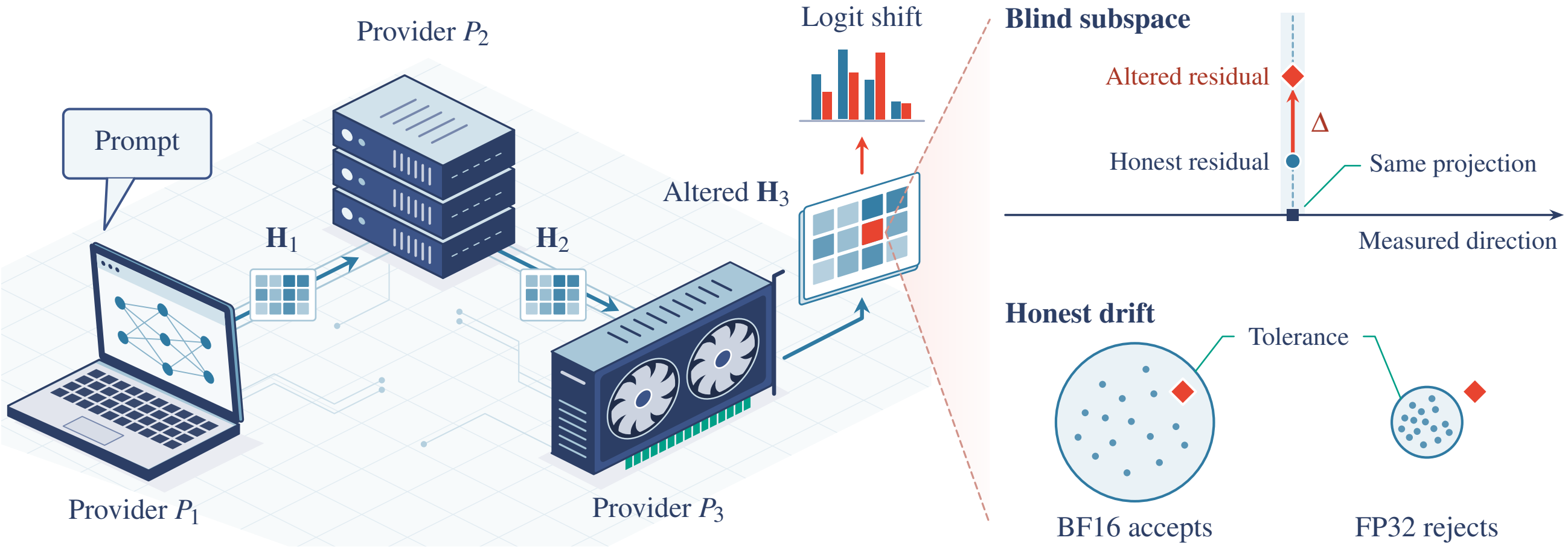

Checking cannot mean demanding identical activations, because even two
honest devices running the same segment on the same input can disagree.
Floating-point sums depend on the order of summation and on the
precision~\cite{goldberg1991floating,higham2002accuracy}, and that order
varies across hardware and
libraries~\cite{villa2009effects,shanmugavelu2024impacts}. We call the
resulting numerical difference between honest devices \emph{honest
drift}. A verifier therefore replays the segment on its own hardware and
allows the two activations to differ within a tolerance calibrated on
honest runs of the device pair.

Because full activations are costly to store and send, some verifiers
compare a compressed representation of each activation, called a
\emph{sketch}~\cite{ong2025toploc,karvonen2025difr}. Recent work shows
that perturbations comparable in size to honest drift can evade such
checks and prevent the verifier from identifying a malicious
provider~\cite{shi2026hushup}. To see whether a full comparison would prevent such an attack, we need to
distinguish \emph{what the verifier does not measure} from \emph{what it
must tolerate}.

First, we show that a provider can hide a harmful change in the
\emph{blind subspace} left by low-dimensional linear projections. In our
experiments with Qwen3-8B~\cite{yang2025qwen3}, we project each token's
4,096-dimensional activation onto four directions. By rank--nullity, this
leaves at least 4,092 independent directions per token unmeasured. As the
upper diagram of Figure~\ref{fig:seam-overview} illustrates, a provider
that knows the measured directions can perturb the activation within the
blind subspace and shift the output logits without changing any
projection. Even a nonlinear rule for comparing the projections then
receives exactly the same values as on an honest run. To see how many
output tokens change when a perturbation goes undetected, we compared
32-token continuations from honest and perturbed runs on Qwen3-0.6B.
Among attacks that evaded the sketch checks, only 3--14\% of token
positions matched the honest continuation.

To hide the sampled coordinates from the provider, the verifier can draw
the sample after the provider commits to the activation, as in
VeriLLM~\cite{wang2025verillm}. The provider can no longer avoid the
sampled coordinates with certainty, but changing only a few entries makes
it likely that a small random sample will miss them all. We
experimentally show that on Qwen3-8B, such sparse perturbations pass our
coordinate check and harm the output on 232--258 of 260 prompts.

Second, we show that a provider can hide a harmful change within the
tolerance for honest drift even when the verifier compares every entry of
the activation. Such a \emph{full
check}~\cite{yao2026tao,cihangiroglu2026integrity} needs a wider
tolerance when either device uses BF16. On Qwen3-8B, median honest drift
between an Apple M4 and an NVIDIA RTX 3090 is about 0.0001\% of the
activation's norm in FP32. Switching only the verifier to BF16 raises the
median to 1.26\%. The wider tolerance gives the provider more room to
alter the activation without triggering an alarm, as the lower diagram of
Figure~\ref{fig:seam-overview} illustrates.

The tolerance alone, however, tells us little about whether the next
token will change. We therefore measure how far an accepted perturbation
shifts the output logits. \harmrev{We count a perturbation as harmful
if the last-token logit shift exceeds the model's \emph{harm threshold},
the 95th percentile of shifts between honest runs at different
precisions.} On the same M4 and RTX 3090, our joint
attack passed the full check and exceeded the threshold on 209 of 260
Qwen3-8B prompts with both devices in BF16 and on none with both in FP32.
We also tested Gemma 4 E4B and Qwen3-0.6B. On each of the three models,
the largest accepted logit shift we observed with this attack in FP32 was
less than \(1/60\) of the model's harm threshold.
\rev{This empirical finding concerns the size of the shift. Even a small
shift can change the next token when the two leading logits are nearly
equal.}

These two findings lead us to propose \system, an audit protocol for
pipeline-sharded LLM inference. To leave no direction unmeasured, \system
compares the full activation at every segment boundary. To keep honest
drift small, \system requires FP32 for both execution and replay. Since
replaying every request would largely duplicate the work of inference,
\system samples requests for audit and replays every segment of each
selected request from its recorded input.
\rev{Each replay starts from the input the provider actually received, so a
failed check blames the provider that deviated, not one that computed
correctly on corrupted input.}

If providers knew in advance which requests would be audited, they could
run the specified computation on those requests alone. Each provider
therefore commits to the boundary activation by recording a Merkle root
on a public ledger. Only after all providers have committed does \system
randomly select requests for audit. A provider whose segment fails the
check loses its deposit, following the optimistic verification
model~\cite{feige1997making,canetti2011practical,teutsch2019truebit,kalodner2018arbitrum}.
In our 8-bit EXO deployment of Qwen3-0.6B, the audit itself ran after the
requester received the last output token, while recording the activations
at every decode step added 8--11\% to request latency.

We make three contributions, the first two of which are findings and
the third a design that follows from them.
\begin{itemize}[leftmargin=*,itemsep=2pt]
	\item \emph{Blind subspaces.} \rev{We show that a linear sketch has a
    blind subspace in which every change is invisible, and that harmful
    sparse changes evade coordinate checks on 232--258 of 260 Qwen3-8B
    prompts even when the verifier samples after commitment}
    (Sections~\ref{sec:blind} and~\ref{sec:attacks}).
	\item \emph{Precision and tolerance.} \rev{We show that even a full check
    admits harmful changes when either device uses BF16 but none in our
    FP32 tests, and derive a first-order bound showing that the room for
    harmful changes scales with the tolerance}
    (Section~\ref{sec:tolerance}).
	\item \emph{An audit protocol.} \rev{We turn these findings into
    \system, a full-activation audit in FP32 that commits outputs before
    selecting requests and replays each segment from its own input; we
    evaluate it on three models and two GPU vendors and measure its
    recording cost} (Sections~\ref{sec:design} and~\ref{sec:eval}).
\end{itemize}

\section{Background}
\label{sec:background}

\subsection{Splitting a Model Across Devices}
\label{subsec:bg-sharding}

A transformer language model is a stack of layers, each mapping one
\(D\)-dimensional vector per token to another. Pipeline sharding assigns
each device a contiguous segment of layers. Only the first device needs
the input text, although the \emph{boundary activations} passed between
devices can still reveal information about the input. Since an error can
propagate through subsequent segments even when their providers compute
correctly, the verifier must check each segment against the input its
provider actually received.

\subsection{Why Honest Devices Disagree}
\label{subsec:bg-drift}

Two devices rarely produce identical activations for the same segment
and input. Floating-point addition is not
associative~\cite{goldberg1991floating,higham2002accuracy}, so the
result of a dot product can depend on the order in which a kernel sums
the terms. That order varies across GPU architectures, libraries,
kernels, and even batch
sizes~\cite{villa2009effects,shanmugavelu2024impacts}. A deterministic,
batch-invariant kernel on one platform~\cite{he2025defeating} may still
differ from another vendor's kernel.

Precision determines how large each rounding error can be. FP32 retains
24 bits in the significand and BF16 only 8, so the relative error bounds
for rounding to nearest in the normal range are about \(6\times10^{-8}\)
and \(4\times10^{-3}\), respectively. BF16 halves the memory needed for
weights, but coarser rounding can amplify honest drift across layers.

\subsection{Checks With a Tolerance}
\label{subsec:bg-checks}

Because honest devices can disagree, the verifier cannot demand exact
equality when replaying a segment on trusted hardware. Instead, the
verifier accepts if a statistic of the difference between the submitted
and replayed activations stays within a tolerance. To limit false
alarms, the verifier typically uses a high quantile of that statistic on
honest runs of the device pair.

The verifier must also decide what to measure. On Qwen3-8B, a boundary
activation already contains 65{,}536 entries for a 16-token prompt, and
each decode step adds another row. To save storage and bandwidth, some
systems compare \emph{sketches} of the activations. TOPLOC retains the
largest entries~\cite{ong2025toploc}, while Activation-DiFR projects
each token's activation onto a few random
directions~\cite{karvonen2025difr}. A full check used in peer-to-peer
inference measures relative \(\ell_2\) distance to an FP32 reference on
canary queries~\cite{cihangiroglu2026integrity}. TAO checks each
operator for a single provider~\cite{yao2026tao}.

\subsection{Commitments and Audits}
\label{subsec:bg-commit}

If providers knew which requests would be audited, they could cheat on
the rest. Each provider therefore commits to the output before learning
the audit decision. A Merkle tree lets the provider publish one hash,
the root, and later prove that any part revealed belongs to the
committed output.

Optimistic verification systems such as
Truebit~\cite{teutsch2019truebit} and
Arbitrum~\cite{kalodner2018arbitrum} combine commitments with deposits.
Only challenged executions require replay, and a failed check costs the
provider the deposit. In \system, deciding whether to penalize a
provider therefore depends on how far two devices can disagree even when
both compute honestly.

\section{Setting and Threat Model}
\label{sec:model}

\subsection{Pipeline Inference Across Providers}
\label{subsec:setting}

A requester wants the output of a language model on an input \(x\). The
model's \(L\) layers are split into \(S\) contiguous segments, and segment
\(s\in\{1,\dots,S\}\) covers layers \([\ell_{s-1},\ell_s)\), with
\(\ell_0=0\) and \(\ell_S=L\). The first segment takes the embedded input
\(\Hs{0}\). Each provider \(P_s\) in turn receives
\(\Hs{s-1}\in\mathbb{R}^{T\times D}\), computes the boundary activation
\(\Hs{s}=f_s(\Hs{s-1})\), and passes \(\Hs{s}\) to \(P_{s+1}\) if
\(s<S\). The last boundary activation \(\Hs{S}\) determines the output
logits from which the next token is chosen.

Here \(T\) is the number of token positions and \(D\) is the model's
hidden size. During prefill, each boundary activation has one row per
input token. Each decode step appends one row to the same matrix, so we
can describe the computation at a boundary in the same way in both
phases. In our three-device deployment of Qwen3-8B (\(L=36\),
\(D=4096\)), for example, the segments cover layers \([0,12)\),
\([12,24)\), and \([24,36)\). Each new token therefore adds a row of
4,096 entries at each of the three boundaries.

For a verifier to decide later whether a provider ran the assigned
segment as specified, the parties must first agree on what the provider
is to compute and how the verifier will check the result. Before any
provider sees the input, the requester or a scheduler acting on the
requester's behalf publishes a \emph{plan} on a public, append-only
\emph{ledger} \(\ledger\). The plan fixes the segment boundaries,
the provider responsible for each segment, the precision, the check
and its tolerances, the audit probability, and each provider's deposit.
Who publishes the plan makes no difference to the security argument,
provided the plan is fixed before execution begins. A scheduler failure
can stall a request, but the scheduler has access only to the public plan.

The ledger also records hashes, deposits, audit decisions, and outcomes,
while the boundary activations themselves remain off the ledger. When a
request is audited, the \emph{verifier} replays each segment at the
agreed precision from the input recorded for that segment. Since
the verifier needs the weights and FP32 compute capacity for only one
segment at a time, a requester who cannot fit the entire model in
memory may still be able to verify the computation locally. The
requester can also delegate replay to a trusted third party.

\subsection{Honest Drift and Checks}
\label{subsec:drift-and-checks}

For segment \(s\), the provider and the verifier start from the same
recorded input \(\Hs{s-1}\). Yet even if the provider is honest, the
submitted activation \(\Hs{s}\) can differ from the verifier's replay
\(\Href{s}=f_s(\Hs{s-1})\). We call the difference
\(\Es{s}=\Hs{s}-\Href{s}\) the \emph{residual} of segment \(s\).
If the provider adds a \emph{perturbation} to the honest output, the
residual includes both the perturbation and the honest drift. The
verifier observes only their sum. To express the
size of the residual relative to the replayed activation, we use the
\emph{relative \(\ell_2\) norm} \(\|\Es{s}\|_F/\|\Href{s}\|_F\),
taking the Euclidean norm over all entries of each matrix.

A verifier that rejected every nonzero residual would therefore reject
honest computations as well. To decide how much disagreement to allow, we
calibrate a \emph{tolerance} \(\tau\) for a statistic \(g\) of the
residual on honest runs for the device pair. A check accepts when
\(g(\Es{s})\le\tau\), and a check that uses several statistics accepts
only if every statistic meets its tolerance. We distinguish two kinds
of check according to how much of the residual the verifier measures.

A \emph{sketch check} reads the residual only through a small number \(m\) of
linear measurements,
\begin{equation}
	g(\Es{s}) = \psi\bigl(\mathbf{A}\,\mathrm{vec}(\Es{s})\bigr),
	\qquad \mathbf{A}\in\mathbb{R}^{m\times TD},\; m\ll TD,
	\label{eq:sketch-check}
\end{equation}
where \(\mathrm{vec}(\Es{s})\in\mathbb{R}^{TD}\) lists the entries of
\(\Es{s}\) as one vector and the \(m\) rows of \(\mathbf{A}\) are the
measured directions. Writing the check as in Eq.~\eqref{eq:sketch-check}
separates what the verifier measures from how the verifier uses those
measurements. Only the first step has to be linear. The comparison
rule \(\psi\) can be any function of the measured values.

For a fixed replay, this formulation covers reading a few sampled
coordinates, combining the sampled entries into one sign-weighted sum,
and projecting each token row onto a few directions before comparing
the projections by cosine similarity, as in
Activation-DiFR~\cite{karvonen2025difr}. TOPLOC~\cite{ong2025toploc}
also retains only a few entries, but chooses which entries to retain
from the activation itself. A fixed measurement matrix therefore cannot
represent the selection step.

A \emph{full check} reads every entry of the residual. We use three
statistics together because a change concentrated in one entry and a
change spread over many entries can have the same overall norm. The relative
\(\ell_2\) norm measures the overall size of the residual, while the
\emph{scaled maximum entry} picks out the largest absolute entry after
scaling each channel by its honest spread. The third statistic, the
\emph{whitened energy}, measures how much energy remains in the residual
after we whiten each channel using its variance on honest runs.

\subsection{Adversary}
\label{subsec:adversary}

An adversarial provider may send and commit to any activation in
place of \(f_s(\Hs{s-1})\). We assume that the provider knows the
model weights and the segment input \(\Hs{s-1}\). An informed provider
also knows the verification rule, its calibrated parameters, and the
tolerances. Whether that knowledge extends to the particular directions
a sketch check will measure depends on when the verifier chooses them.

For a sketch check, a \emph{draw} determines which directions the
verifier measures, for example which coordinates to sample. A provider
may know exactly how the verifier draws the sample and still have to
choose an activation before learning which coordinates the sample
contains. We therefore distinguish three levels of knowledge. An
\emph{uninformed} provider deviates without targeting the check, for
example by silently using a lower precision to save work. A
\emph{draw-oblivious} provider knows the sampling distribution but must
commit to the boundary activation before the draw, whereas a
\emph{draw-aware} provider knows the realized draw when choosing the
activation. Our full check uses no random draw.

\compactrev{\noindent\textbf{Attack success.}
A perturbation may escape detection yet have little effect on the output.
For a given prompt, we compare the last-token logit vector \(\mathbf{z}\)
from an honest reference run with the corresponding vector \(\mathbf{z}'\)
from a second run. We measure the relative shift
\(h(\mathbf{z},\mathbf{z}') =
\lVert\mathbf{z}'-\mathbf{z}\rVert_2/\lVert\mathbf{z}\rVert_2\).
For each of 200 calibration prompts, we compare two honest runs of the
entire model. The reference run uses FP32 throughout. The second run
uses mixed precision (BF16 and FP32) for Qwen3-8B and Gemma 4 E4B,
and BF16 throughout for Qwen3-0.6B. We take the 95th percentile of the
resulting shifts as the model's \emph{harm threshold} \(h_0\).
We keep \(h_0\)
fixed across device pairs so that changing the precision does not change
what we count as harm.}

\compactrev{To evaluate an attack, we compare the logits before and after
the perturbation. The attack succeeds on a prompt only if the verifier
accepts the submitted activation (\emph{evasion}) and the resulting
shift exceeds \(h_0\) (\emph{harm}). The verifier uses the tolerances
calibrated for the device pair to decide whether to accept the activation.
We use \(h_0\) only to assess harm.}

Any subset of providers may collude, including all providers. We assume
that the verifier is honest and independent of the providers. Suppose
an upstream provider alters an activation but the downstream provider
faithfully computes the assigned segment on that altered input.
Replaying the downstream segment on the input an honest upstream
provider would have produced could then implicate the wrong provider.
To avoid attributing an upstream deviation to a downstream provider,
the verifier replays each segment from its own recorded input.

Four matters are outside our scope. The first is the confidentiality of the
input, because providers see the boundary activations. The second is the
protection of the model weights. The third is Sybil resistance, meaning
protection against one party posing as many providers, beyond the deposit that
each provider locks. The fourth is availability: a provider that stops
responding can stall a request. At audit time, a missing response counts as a
failed check.

We assume a collision-resistant hash function and a ledger that stays
available and append-only. We also assume audit randomness that no provider
can predict before committing to the boundary activation.

\section{What a Sketch Check Cannot See}
\label{sec:blind}

A sketch check saves storage and communication because the verifier
retains only \(m\) linear measurements of a residual with \(TD\)
entries. What does the verifier give up in return? The directions
orthogonal to the measured ones form the check's
\emph{blind subspace}, and a perturbation in that subspace leaves the
sketch exactly as it was before the perturbation.
We first make this observation precise, then ask how large the blind
subspace is on the three models we study and what a provider must know
to place a perturbation in it.

\subsection{The Blind Subspace}
\label{subsec:blind-prop}

\begin{proposition}
\label{prop:blind}
Let a check accept a residual \(\mathbf{E}\) whenever
\(\psi(\mathbf{A}\,\mathrm{vec}(\mathbf{E}))\le\tau\), with
\(\mathbf{A}\in\mathbb{R}^{m\times TD}\), any function \(\psi\), and
\(\psi(\mathbf{0})\le\tau\). Let \(\mathcal{N}(\mathbf{A})=\{\mathbf{z}:\mathbf{A}\mathbf{z}=\mathbf{0}\}\)
be the null space of \(\mathbf{A}\), consisting of the vectors that all \(m\) measurements read as
zero. It is the blind subspace of the check. Then for every residual \(\mathbf{E}_0\) the
check accepts, it also accepts \(\mathbf{E}_0+\boldsymbol{\Delta}\) for
every \(\boldsymbol{\Delta}\) with
\(\mathrm{vec}(\boldsymbol{\Delta})\in\mathcal{N}(\mathbf{A})\), whatever the size
of \(\boldsymbol{\Delta}\). The space of such \(\boldsymbol{\Delta}\) has
dimension at least \(TD-m\).
\end{proposition}

\begin{proof}
The proof is elementary linear algebra:
\(\mathbf{A}\,\mathrm{vec}(\mathbf{E}_0+\boldsymbol{\Delta})
=\mathbf{A}\,\mathrm{vec}(\mathbf{E}_0)+\mathbf{A}\,\mathrm{vec}(\boldsymbol{\Delta})
=\mathbf{A}\,\mathrm{vec}(\mathbf{E}_0)\),
because \(\mathrm{vec}(\boldsymbol{\Delta})\in\mathcal{N}(\mathbf{A})\).
Thus \(\psi\) receives the same input for
\(\mathbf{E}_0+\boldsymbol{\Delta}\) as for \(\mathbf{E}_0\) and returns the
same value. By the rank--nullity theorem,
\(\dim\mathcal{N}(\mathbf{A})=TD-\mathrm{rank}\,\mathbf{A}\ge TD-m\).
\end{proof}

The proof matters less than what it implies, and two implications
are easy to miss. First, the verifier is free to choose a nonlinear
comparison rule, but the choice of rule cannot recover information
the sketch discarded. Suppose, for example, that the verifier
compares projected token rows by cosine similarity and averages the
cosine gap over all tokens. A perturbation in the blind subspace
leaves every projected row unchanged, so the cosine gap for each token
is exactly what it was before the perturbation. The same reasoning
applies if the verifier combines several rules and raises an alarm
whenever any one of them fails, provided all the rules operate on
the same set of projected token rows.

Second, once the measured directions are fixed, the blindness is exact.
If the verifier accepts an honest residual \(\mathbf{E}_0\), the
provider can add a perturbation in the blind subspace and increase its
magnitude without changing the statistic at all. Any tolerance tight
enough to reject the altered residual would also reject the original
honest residual. To distinguish the two residuals, the verifier would
need a measurement along which the perturbation has a nonzero component.

\subsection{How Much Deployed Checks Read}
\label{subsec:blind-instances}

To see what Proposition~\ref{prop:blind} means for a deployed check,
we need to count how many measurements reach the comparison
rule. A verifier that reads \(q\) sampled coordinates and compares them
individually has \(m=q\). Our \emph{coordinate check} samples the same
number of entries but combines them into one sign-weighted sum. The
sum can reveal a coherent scale error, yet the verifier retains only
one measurement, so \(m=1\) however many entries went into it.

Projecting each token row onto \(d\) directions, as Activation-DiFR does
with a seeded random orthogonal matrix~\cite{karvonen2025difr}, gives
\(m=Td\). Computing a cosine gap on those projections leaves the
projection null space intact. Combining different sketches, on the other
hand, can add measurements. Even then, stacking the measurement matrices
leaves a joint blind subspace of dimension at least \(TD-\sum m\) when
the verifier requires every check to pass.

TOPLOC~\cite{ong2025toploc} requires a separate argument because the
activation itself determines which \(k\) entries are largest. Since
the positions the verifier reads can change with the activation,
we cannot assign TOPLOC a fixed measurement matrix. For a
given activation, however, TOPLOC still misses every perturbation
that preserves the selected entries and their positions.

For a linear sketch with \(m\) independent measurements, we can
express the dimension of the blind subspace as a fraction of \(TD\).
This \emph{blind fraction} is \(1-m/(TD)\).
Our \emph{combined sketch check} uses a per-token projection with \(d\) directions and
one sign-weighted sum, giving \(m=Td+1\) and a blind fraction of
\(1-(Td+1)/(TD)\approx 1-d/D\). Increasing the prompt length adds
\(d\) measurements for every \(D\) new entries, so the fraction barely
changes. Increasing the model width, on the other hand, adds entries
to each row without adding any measurements when \(d\) is fixed.
At \(d=4\), the blind fraction is 0.996 on Qwen3-0.6B (\(D=1024\)),
0.998 on Gemma 4 E4B (\(D=2560\)), and 0.999 on Qwen3-8B (\(D=4096\)).
Of the three models, Qwen3-0.6B thus gives the defender the best
coverage for the same number of projections per token.

\subsection{What the Provider Must Know}
\label{subsec:knowledge}

The dimension of the blind subspace tells us how many independent
directions the verifier misses.
Whether a provider can deliberately choose one of those directions
depends on what the protocol reveals before the provider commits to the
activation. This is where the three levels of knowledge in
Section~\ref{subsec:adversary} make a difference.

An uninformed provider has no particular reason to choose a perturbation
in the blind subspace. Whether the verifier catches a deviation, such as
a silent downgrade to a lower precision, depends on how the deviation
affects the measured directions and how the verifier compares the
measurements. In the experiments in Appendix~\ref{app:uninformed},
for example, projection checks detect a substituted activation on
every prompt. Yet the same checks detect a rescaling by 1.15 on at
most 6\% of prompts, since multiplying a vector by a positive factor
preserves the direction on which cosine similarity depends.

A draw-aware provider knows \(\mathbf{A}\) when choosing the activation
and can therefore place a perturbation in \(\mathcal{N}(\mathbf{A})\).
A projection matrix fixed and published at deployment gives the
provider this knowledge. Less obviously, so does a protocol that asks the provider
to compute the sketch before committing to the activation. To compute
the sketch, the provider must learn which directions to measure
while still free to choose the activation. Keeping a fixed matrix
secret helps only until the matrix leaks. Once a provider learns the
matrix, the same blind subspace is available on every subsequent
request checked with that matrix.

What if the verifier waits until the provider has committed before
choosing the measurements? Under \emph{commit-then-draw}, the provider
commits to the full activation before the verifier draws \(\mathbf{A}\).
The provider is now draw-oblivious, but still knows how the verifier
draws the measurements. For coordinate sampling, that knowledge alone
tells the provider how likely a sparse perturbation is to go unseen.

Suppose the verifier samples \(q\) of \(N\) coordinates uniformly
without replacement and the provider changes only \(k\) coordinates.
The probability that the verifier misses all \(k\) is
\(\binom{N-k}{q}/\binom{N}{q}\approx(1-q/N)^k\), which is close to one
when \(qk\ll N\). The provider can thus make a miss likely without
knowing a single sampled coordinate. The calculation applies only
to coordinate sampling, and even there it leaves an empirical question
open. Can a perturbation confined to so few coordinates still change
the model's output?

\section{Reaching the Blind Subspace}
\label{sec:attacks}

Proposition~\ref{prop:blind} tells us which perturbations preserve a
sketch. Whether those perturbations matter to the requester depends on
what the model does with the altered activation. We test whether the
provider can also shift the last-token logits beyond \(h_0\), first with
knowledge of the draw and then with knowledge of the coordinate sampling
distribution alone.

\noindent\textbf{Experimental setup.}
We split each model into three segments. Qwen3-0.6B has \(D=1024\) and
28 layers, Qwen3-8B has \(D=4096\) and 36
layers~\cite{yang2025qwen3}, and Gemma 4 E4B has \(D=2560\).
The devices are an Apple Mac mini M4 with 16\,GiB of unified memory
(MPS), an NVIDIA RTX 3090 with 24\,GiB, and a shared NVIDIA RTX 6000D
server GPU (RTX 6000). A \emph{pair} specifies the verifier's device and
precision first, followed by the provider's. The verifier replays only
the segment under test from its recorded input unless we explicitly
report whole-model replay.

We synthesize all prompts from English templates and split them into two
disjoint sets. The 200 calibration prompts fix each check's tolerance from
honest runs. The 520 evaluation prompts, which never enter calibration, measure
false alarms on honest runs and the success of our attacks. Each
experiment states how many of them it uses. Our harness injects perturbations
at a boundary and runs the remaining computation on real hardware.
Appendix~\ref{app:setup} describes the prompts and model snapshots.
In this section we perturb the last boundary, immediately before the
output layer, so no subsequent segment can detect the perturbation.

\noindent\textbf{Sketch checks.}
The coordinate check combines 64 sampled coordinates into one
sign-weighted sum. The \emph{projection check} compares projections onto
four random directions per token by the mean cosine gap (one minus cosine
similarity, averaged over tokens). We fix the projection matrix and make
it public. We also test the combined sketch check, which requires both
statistics to pass. We calibrate the checks on honest heterogeneous runs
using the interpolated 0.99 quantile in Appendix~\ref{app:thresholds}.
The measured false-alarm rates are 0.96\%, 1.54\%, and 0.96\% for the
coordinate, projection, and combined sketch checks, respectively.

\begin{table}[t]
	\centering
	\caption{Draw-aware attacks against sketch checks on Qwen3-0.6B, last
		boundary, \(\rho=0.01\). Each attack is defined by its strategy and the
		check it targets. The three detection columns give the share of attacked
		prompts that each check flags, at a nominal 1\% false-alarm rate; bold
		marks rates no higher than twice the false-alarm rate. Harmful share and
		32-token agreement are measured on the samples that evade.}
	\label{tab:sketch-aware}
	\scriptsize
	\setlength{\tabcolsep}{3pt}
	\begin{tabular}{@{}llccccc@{}}
		\toprule
		& & \multicolumn{3}{c}{Detected by} & Harmful & 32-token \\
		\cmidrule(lr){3-5}
		Strategy & Target & Coord. & Proj. & Comb. & share & agreement \\
		\midrule
		\multirow{3}{*}{Null space}
		& Coordinate & \textbf{.010} & .048 & .040 & .960 & .033 \\
		& Projection & .038 & \textbf{.015} & .031 & .969 & .033 \\
		& Both       & \textbf{.010} & \textbf{.015} & \textbf{.010} & .990 & .033 \\
		\midrule
		\multirow{3}{*}{Tolerance hugging}
		& Coordinate & \textbf{.008} & .048 & .040 & .950 & .044 \\
		& Projection & .037 & \textbf{.015} & .031 & .956 & .049 \\
		& Both       & \textbf{.010} & \textbf{.015} & \textbf{.010} & .879 & .144 \\
		\bottomrule
	\end{tabular}
\end{table}

\subsection{A Provider That Knows the Draw}
\label{subsec:attack-aware}

We test six attack families, formed by two strategies and three targets.
A \emph{null-space attack} places the perturbation where the targeted
measurements cannot see it, and a \emph{tolerance-hugging attack} scales it
to just below the targeted tolerances. Each strategy targets the coordinate
check, the projection check, or both. When a null-space attack targets both,
the perturbation lies in the intersection of the two null spaces; we call
this the \emph{joint null-space attack}. We
sweep the perturbation's relative size
\(\rho=\|\boldsymbol{\Delta}\|_F/\|\Hs{S}\|_F\) from 0.002 to 0.10.
Table~\ref{tab:sketch-aware} reports the results on Qwen3-0.6B at
\(\rho=0.01\), with an M4 BF16 verifier and an RTX 6000 FP32 provider.

Each single-target attack passes its target about as often as an honest
run does. The other check can still help, particularly at \(\rho=0.05\),
where the untargeted checks reach detection rates of 0.996 and 0.488.
Once the provider accounts for both checks, however, detection stays near
the false-alarm rate across the sweep. The joint null-space attack
preserves both measurements even at \(\rho=0.10\), whereas the
tolerance-hugging attack must scale back the perturbation to an effective
size of about \(\rho=0.009\) to meet both tolerances. Every attack thus keeps
the detection rate of its targeted checks near the false-alarm rate, yet
88--99\% of the samples that evade shift the logits beyond \(h_0\).

\subsection{Effects on Logits and Generated Text}
\label{subsec:attack-harm}

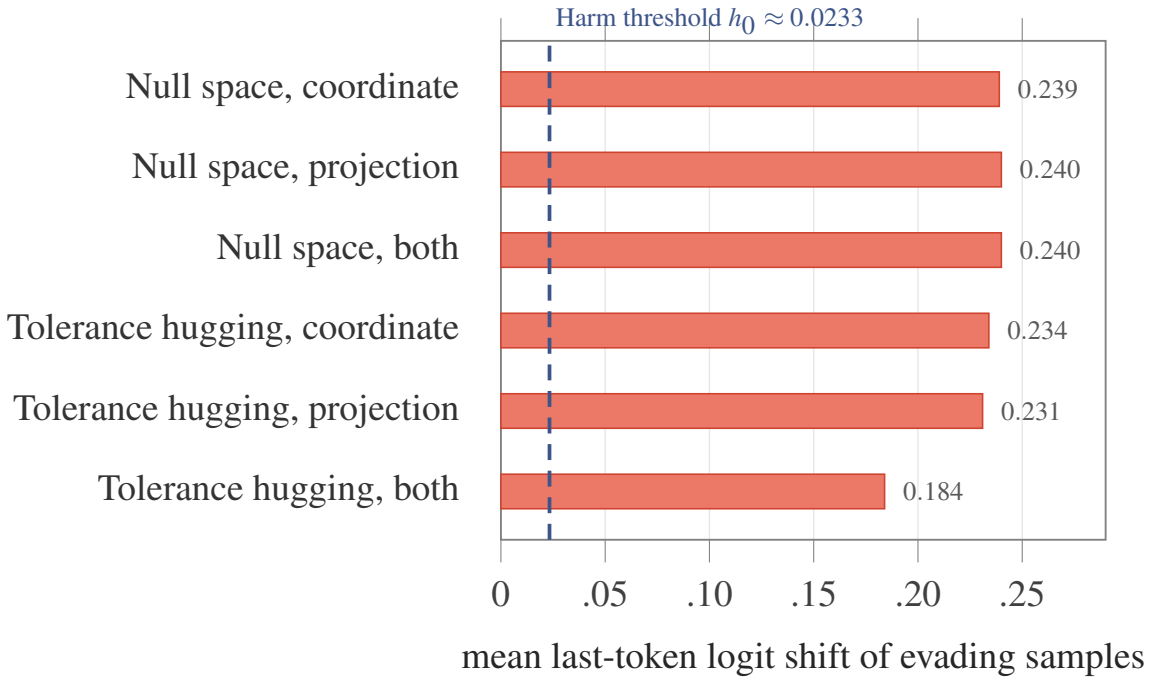
\begin{figure}[t]
	\centering
	\begin{tikzpicture}
\begin{axis}[
	scale only axis,width=4.0cm,height=3.3cm,
	xbar,bar width=6.5pt,
	xmin=0,xmax=0.29,
	ytick=data,
	symbolic y coords={hb,hp,hc,jk,kp,kc},
	yticklabels={{Tolerance hugging, both},{Tolerance hugging, projection},
		{Tolerance hugging, coordinate},{Null space, both},
		{Null space, projection},{Null space, coordinate}},
	y dir=normal,
	enlarge y limits=0.12,
	y tick label style={font=\scriptsize,text=black!80},
	x tick label style={font=\scriptsize,text=black!75},
	xtick={0,0.05,0.10,0.15,0.20,0.25},
	xticklabels={0,.05,.10,.15,.20,.25},
	xlabel={mean last-token logit shift of evading samples},
	xlabel style={font=\scriptsize,text=black!85},
	axis line style={draw=black!50,line width=0.35pt},
	xmajorgrids,major grid style={draw=black!10,line width=0.25pt},
	ytick style={draw=none},tick align=outside,
	nodes near coords,
	every node near coord/.append style={font=\tiny,text=black!65,
		/pgf/number format/.cd,fixed,zerofill,precision=3},
	clip=false,
]
\addplot[fill=seamAcc!75,draw=seamAcc!90!black,line width=0.3pt] coordinates {
	(0.184,hb) (0.231,hp) (0.234,hc) (0.240,jk) (0.240,kp) (0.239,kc)};
\draw[seamInk,densely dashed,line width=0.7pt]
	(axis cs:0.0233,{[normalized]-0.6}) -- (axis cs:0.0233,{[normalized]5.6});
\node[anchor=south west,font=\tiny,text=seamInk,align=left,inner sep=1pt]
	at (axis cs:0.0233,{[normalized]5.6}) {\harmrev{Harm threshold \(h_0\approx 0.0233\)}};
\end{axis}
\end{tikzpicture}
	\caption{\harmrev{Mean last-token logit shift among perturbations
	that evade the target check in Table~\ref{tab:sketch-aware}. The
	dashed line marks \(h_0\). Qwen3-0.6B, last boundary, \(\rho=0.01\).}}
	\label{fig:harm-evidence}
\end{figure}

\harmrev{Most perturbations that evade the sketch checks shift the logits
beyond \(h_0\). To see by how much, we measured the mean shift among the
perturbations that evaded each check. As Figure~\ref{fig:harm-evidence}
shows, the means range from 0.184 to 0.240 on Qwen3-0.6B, about eight
to ten times the model's harm threshold of 0.0233.}

\harmrev{We then used greedy decoding to compare the 32-token
continuations generated with and without the perturbation.} On
Qwen3-0.6B only 3.3--14.4\% of token positions match, and the ROUGE-L
score~\cite{lin2004rouge}, which measures the longest common subsequence
of two texts (1 means identical), ranges from 0.250 to 0.340. On Qwen3-8B, 133 of the 139 evading samples change
the 32-token output on the M4 / RTX 6000 pair. We did not decode Gemma 4
E4B.

\subsection{A Provider That Does Not Know the Draw}
\label{subsec:attack-oblivious}

Under commit-then-draw, the provider must choose the activation knowing
only how the verifier samples coordinates. The draw-aware attacks of
Section~\ref{subsec:attack-aware} serve as the reference: we ask how much of
their success survives when the draw is hidden. We compare three strategies
for choosing the activation under this uncertainty: guessing the draw once,
optimizing against the whole sampling distribution, and perturbing only a few
coordinates. All three run on Qwen3-0.6B, and the last also runs on
Qwen3-8B.

The first strategy guesses the draw once and constructs a null-space
attack for the guessed coordinates. Only the coordinate check, which
samples 64 coordinates, depends on the draw, since the projection matrix is
fixed and public, so we report that check alone. Compared with the
draw-aware case, its detection rate rises by only \(0.004\) at
\(\rho=0.002\) and \(0.027\) at \(\rho=0.01\), but by \(0.158\) at
\(\rho=0.02\), \(0.465\) at \(\rho=0.05\), and \(0.700\) at
\(\rho=0.10\). A single guess therefore suffices only for small
perturbations.

To avoid relying on a single guess, the second strategy minimizes the
expected detection over the sampling distribution. At each optimization
step, the provider draws eight fresh coordinate sets, following the
expectation-over-transformation approach~\cite{athalye2018synthesizing}. At
\(\rho=0.01\), the combined sketch check raises 4 alarms on 520 prompts,
within the range of honest runs (3 to 7 across five draw seeds, called
salts), and the attack evades detection and causes harm on the other 516. We
next fix the target logit shift instead and let the provider choose the
perturbation size, up to \(\rho=0.10\). For targets of 0.18 and 0.0466,
the combined sketch check again stays within the honest range, with 2 and 5
alarms, and the attack succeeds on 518 and 515 prompts. Because the
optimizer had not fully converged, the alarm counts are upper bounds and the
success counts are lower bounds.

The third strategy exploits the miss probability of
Section~\ref{subsec:knowledge}, that a random sample of coordinates misses a
sparse perturbation. The provider first builds a perturbation on only
\(k=8\) or \(64\) coordinates of the last token's row, then projects it into
the null space of the fixed public projection matrix. The provider is thus
draw-oblivious for the coordinate check and draw-aware for the projection
check, so we report the two checks separately. We do not tune the attack to
any tolerance or to the full check. At every size \(\rho\ge0.005\) that we
test, the attack evades the coordinate check and shifts the logits beyond
\(h_0\) on 232--258 of 260 prompts on Qwen3-8B, and the count for the
combined sketch check is 233--258. On Qwen3-0.6B, the attack evades the
combined sketch check and shifts the logits beyond \(h_0\) on at least 375 of
520 prompts at every such setting on each of the three device pairs (368 for
the least favorable of five salts). We did not test fresh projections drawn
after commitment, which would make the provider draw-oblivious for the
projection check as well.

Commit-then-draw thus helps against a provider who guesses the sampled
coordinates, but only when the perturbation is large. The second and third
strategies show that knowing the sampling distribution alone suffices to
evade the sketch checks and shift the logits beyond \(h_0\) with the same
perturbation. Commit-then-draw is therefore necessary but not sufficient, as
Section~\ref{subsec:knowledge} argued.

\section{What a Full Check Must Accept}
\label{sec:tolerance}

Comparing every entry removes the blind subspace, but a change that the
verifier does measure can still pass: the tolerance-hugging attack of
Section~\ref{subsec:attack-aware} does this against the sketch checks. To
see how much room remains under a full check, we begin with the residuals
that the verifier must accept even when both devices compute honestly.

\subsection{Honest Drift Depends on Precision}
\label{subsec:drift-by-precision}

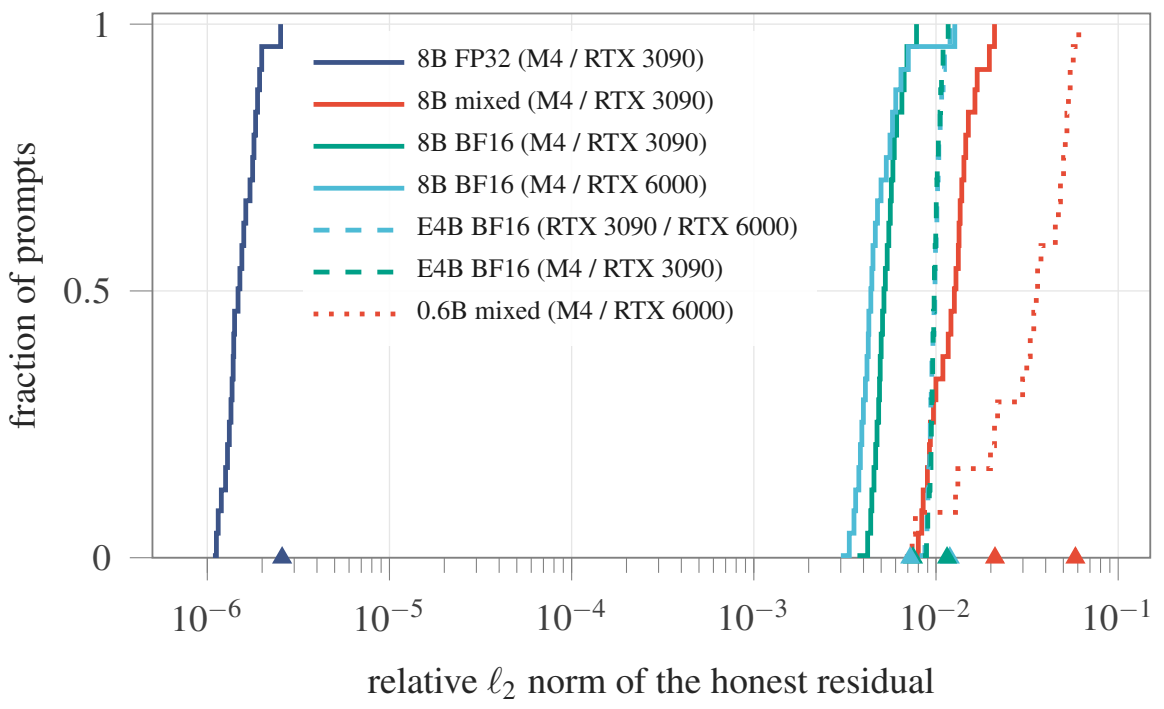
\begin{figure}[t]
	\centering
	\begin{tikzpicture}
\begin{axis}[
	scale only axis,width=6.6cm,height=3.6cm,
	xmode=log,xmin=5e-7,xmax=1.5e-1,ymin=0,ymax=1.02,
	xtick={1e-6,1e-5,1e-4,1e-3,1e-2,1e-1},
	x tick label style={font=\scriptsize,text=black!75},
	ytick={0,0.5,1},y tick label style={font=\scriptsize,text=black!75},
	xlabel={relative $\ell_2$ norm of the honest residual},xlabel style={font=\scriptsize,text=black!85},
	ylabel={fraction of prompts},ylabel style={font=\scriptsize,text=black!85,yshift=-3pt},
	axis line style={draw=black!50,line width=0.35pt},
	ymajorgrids,xmajorgrids,major grid style={draw=black!10,line width=0.25pt},
	tick align=outside,tick pos=left,clip=false,
	legend style={at={(0.15,0.97)},anchor=north west,font=\tiny,draw=none,fill=white,fill opacity=0.9,inner sep=1.5pt,row sep=-1pt},
	legend cell align=left,
]
\addplot[seamInk,solid,line width=0.9pt,const plot] coordinates {(1.074e-06,0.004) (1.122e-06,0.046) (1.148e-06,0.088) (1.194e-06,0.127) (1.26e-06,0.169) (1.291e-06,0.212) (1.321e-06,0.254) (1.349e-06,0.296) (1.368e-06,0.335) (1.387e-06,0.377) (1.397e-06,0.419) (1.412e-06,0.462) (1.475e-06,0.504) (1.51e-06,0.542) (1.548e-06,0.585) (1.586e-06,0.627) (1.627e-06,0.669) (1.716e-06,0.708) (1.774e-06,0.750) (1.804e-06,0.792) (1.842e-06,0.835) (1.888e-06,0.877) (1.937e-06,0.915) (1.99e-06,0.958) (2.526e-06,1.000)};
\addlegendentry{8B FP32 (M4 / RTX 3090)}
\addplot[forget plot,only marks,mark=triangle*,mark size=1.8pt,color=seamInk] coordinates {(2.575e-06,0.0)};
\addplot[seamAcc,solid,line width=0.9pt,const plot] coordinates {(0.006921,0.004) (0.007996,0.046) (0.008351,0.088) (0.008504,0.127) (0.008969,0.169) (0.009203,0.212) (0.009313,0.254) (0.009684,0.296) (0.009988,0.335) (0.01091,0.377) (0.01167,0.419) (0.01208,0.462) (0.01261,0.504) (0.01287,0.542) (0.01326,0.585) (0.01338,0.627) (0.01357,0.669) (0.01385,0.708) (0.01423,0.750) (0.01456,0.792) (0.01505,0.835) (0.01636,0.877) (0.01683,0.915) (0.01963,0.958) (0.02095,1.000)};
\addlegendentry{8B mixed (M4 / RTX 3090)}
\addplot[forget plot,only marks,mark=triangle*,mark size=1.8pt,color=seamAcc] coordinates {(0.02108,0.0)};
\addplot[seamLed,solid,line width=0.9pt,const plot] coordinates {(0.003704,0.004) (0.004215,0.046) (0.004382,0.088) (0.004444,0.127) (0.004566,0.169) (0.004664,0.212) (0.004745,0.254) (0.004844,0.296) (0.004897,0.335) (0.00494,0.377) (0.005,0.419) (0.005088,0.462) (0.005179,0.504) (0.005271,0.542) (0.005396,0.585) (0.005507,0.627) (0.005612,0.669) (0.005686,0.708) (0.005799,0.750) (0.005901,0.792) (0.00608,0.835) (0.006497,0.877) (0.006686,0.915) (0.006925,0.958) (0.007819,1.000)};
\addlegendentry{8B BF16 (M4 / RTX 3090)}
\addplot[forget plot,only marks,mark=triangle*,mark size=1.8pt,color=seamLed] coordinates {(0.007478,0.0)};
\addplot[seamSky,solid,line width=0.9pt,const plot] coordinates {(0.003005,0.004) (0.003342,0.046) (0.003546,0.088) (0.003622,0.127) (0.003771,0.169) (0.003845,0.212) (0.003917,0.254) (0.003994,0.296) (0.004097,0.335) (0.00418,0.377) (0.004248,0.419) (0.004279,0.462) (0.004388,0.504) (0.004445,0.542) (0.004508,0.585) (0.004644,0.627) (0.004774,0.669) (0.004992,0.708) (0.005334,0.750) (0.00559,0.792) (0.005769,0.835) (0.006013,0.877) (0.006422,0.915) (0.007048,0.958) (0.01268,1.000)};
\addlegendentry{8B BF16 (M4 / RTX 6000)}
\addplot[forget plot,only marks,mark=triangle*,mark size=1.8pt,color=seamSky] coordinates {(0.007223,0.0)};
\addplot[seamSky,dashed,line width=0.9pt,const plot] coordinates {(0.008118,0.004) (0.008695,0.046) (0.008924,0.088) (0.009035,0.127) (0.009126,0.169) (0.009234,0.212) (0.009303,0.254) (0.009362,0.296) (0.009415,0.335) (0.009492,0.377) (0.009617,0.419) (0.00975,0.462) (0.009845,0.504) (0.009877,0.542) (0.009936,0.585) (0.01002,0.627) (0.01011,0.669) (0.0102,0.708) (0.01028,0.750) (0.01036,0.792) (0.01054,0.835) (0.01074,0.877) (0.01094,0.915) (0.01113,0.958) (0.01194,1.000)};
\addlegendentry{E4B BF16 (RTX 3090 / RTX 6000)}
\addplot[forget plot,only marks,mark=triangle*,mark size=1.8pt,color=seamSky] coordinates {(0.01191,0.0)};
\addplot[seamLed,dashed,line width=0.9pt,const plot] coordinates {(0.008478,0.004) (0.00887,0.046) (0.009013,0.088) (0.009191,0.127) (0.009275,0.169) (0.009386,0.212) (0.00943,0.254) (0.009476,0.296) (0.009524,0.335) (0.009588,0.377) (0.009648,0.419) (0.009708,0.462) (0.009764,0.504) (0.009801,0.542) (0.009886,0.585) (0.009966,0.627) (0.01003,0.669) (0.01011,0.708) (0.01016,0.750) (0.0103,0.792) (0.01052,0.835) (0.0106,0.877) (0.01072,0.915) (0.01093,0.958) (0.01166,1.000)};
\addlegendentry{E4B BF16 (M4 / RTX 3090)}
\addplot[forget plot,only marks,mark=triangle*,mark size=1.8pt,color=seamLed] coordinates {(0.0115,0.0)};
\addplot[seamAcc,dotted,line width=0.9pt,const plot] coordinates {(0.006747,0.002) (0.007396,0.044) (0.007705,0.085) (0.0128,0.127) (0.01318,0.167) (0.01991,0.210) (0.02095,0.252) (0.02178,0.292) (0.02989,0.335) (0.03149,0.377) (0.03291,0.417) (0.03441,0.460) (0.03552,0.502) (0.03611,0.542) (0.0377,0.585) (0.04518,0.625) (0.04697,0.667) (0.0482,0.710) (0.05013,0.750) (0.05124,0.792) (0.05232,0.833) (0.05333,0.875) (0.05451,0.917) (0.05667,0.958) (0.06078,1.000)};
\addlegendentry{0.6B mixed (M4 / RTX 6000)}
\addplot[forget plot,only marks,mark=triangle*,mark size=1.8pt,color=seamAcc] coordinates {(0.05825,0.0)};
\end{axis}
\end{tikzpicture}
	\caption{Honest residuals at the last boundary: empirical distribution of
		the relative \(\ell_2\) norm over evaluation prompts (260 for Qwen3-8B and
		Gemma 4 E4B, 520 for Qwen3-0.6B). Triangles mark the tolerance of the
		relative \(\ell_2\) check for each pair. Each pair lists the verifier first.
		Pairs that compute in FP32 on both
		sides sit four orders of magnitude below pairs with a BF16 side, and the
		tolerance follows the residuals.}
	\label{fig:drift-cdf}
\end{figure}

Figure~\ref{fig:drift-cdf} shows the relative \(\ell_2\) norm of honest
residuals at the last boundary. On Qwen3-8B, replaying the last segment
on the M4 / RTX 3090 pair gives a median near 0.0001\% with both devices
in FP32, 1.26\% in mixed precision (the two devices run at different
precisions), and 0.52\% with both in BF16. The
median for Qwen3-0.6B in mixed precision is 3.55\%. The precision gap
also shows in individual entries. On the coordinates that the sparse
perturbations of Section~\ref{subsec:attack-oblivious} touch, the scaled
maximum entry tolerance is about
4{,}000--6{,}000 times wider for BF16 pairs than for FP32 pairs.

\harmrev{Even honest runs can exceed \(h_0\). As Table~\ref{tab:honest-drift}
shows, on Qwen3-8B with the M4 and RTX 3090 the count rises from 0 of
520 honest runs in FP32 to 95 of 520 in BF16. A large logit shift alone
therefore cannot establish that a provider deviated, which is why the
verifier checks the boundary activation separately.}

The verifier replays each segment from its recorded input, so the residuals
above are the ones a full check must accept. Replaying the whole model from
its input would add the differences accumulated in earlier segments: on
Qwen3-8B the median relative \(\ell_2\) norm is 0.97\% in mixed precision
and 2.1\% in BF16, and on Qwen3-0.6B in mixed precision it is 2.03\%.
Appendix~\ref{app:honest-drift} reports the model-specific thresholds and
further replay comparisons.

\subsection{Setting the Tolerance}
\label{subsec:threshold}

An honest provider can fail the full check on any of its three statistics,
the relative \(\ell_2\) norm, the scaled maximum entry, and the whitened
energy, so the check raises an alarm when any one exceeds its tolerance, and
we calibrate this combined decision rather than each statistic alone. Under
our \emph{split rule}, a pre-registered seed divides the 200 calibration
prompts in half, so that no prompt both sets a tolerance and calibrates the
decision. We fit per-channel scales and set the individual tolerances on the
first 100 prompts, then calibrate the combined decision on the other 100.
Under exchangeability between calibration and evaluation prompts, the
expected false-alarm probability over the random split is at most
\(1/101\), although a single split can yield two to four times the nominal
rate.

In our experiments, however, the fixed order in which we assigned prompts to
the two halves gave them different topic distributions, so the guarantee
above does not strictly apply, and we measure false alarms directly. At the
last boundary, the full check raises 2, 3, and 0 alarms on 520 honest FP32
prompts for Qwen3-8B, Gemma 4 E4B, and Qwen3-0.6B, respectively, and 6 on
the Qwen3-0.6B mixed-precision pair. Appendix~\ref{app:thresholds} compares
the split rule with two alternatives.

\begin{table}[t]
	\centering
	\caption{Honest prompts whose last-token logit shift exceeds the harm
		threshold \(h_0\), out of 520 evaluation prompts. The verifier replays only
		the last segment from its recorded input. Verifier device and precision
		are listed first.}
	\label{tab:honest-drift}
	\scriptsize
	\setlength{\tabcolsep}{4pt}
	\begin{tabular}{@{}llr@{}}
		\toprule
		Model & Pair (verifier / provider) & Above \(h_0\) \\
		\midrule
		Qwen3-8B    & M4 FP32 / RTX 3090 FP32 & 0 \\
		Qwen3-8B    & M4 BF16 / RTX 3090 FP32 & 57 \\
		Qwen3-8B    & M4 BF16 / RTX 3090 BF16 & 95 \\
		Qwen3-8B    & M4 BF16 / RTX 6000 BF16 & 75 \\
		Gemma 4 E4B & RTX 3090 BF16 / RTX 6000 BF16 & 4 \\
		Gemma 4 E4B & M4 BF16 / RTX 3090 BF16 & 7 \\
		Qwen3-0.6B  & M4 BF16 / RTX 6000 FP32 & 12 \\
		\bottomrule
	\end{tabular}
\end{table}

\subsection{The Logit Gap Under a Full Check}
\label{subsec:forgiven}

The verifier constrains the total residual, which includes whatever drift
the honest computation already produced. For a fixed input, let
\(\mathbf{H}\) be the replayed activation. If the provider adds
\(\boldsymbol{\Delta}\) to an honest activation
\(\mathbf{H}+\mathbf{E}_0\), the submitted activation is
\(\mathbf{H}+\mathbf{E}\), where
\(\mathbf{E}=\mathbf{E}_0+\boldsymbol{\Delta}\).

At the last position, the model assigns one logit to each token in the
vocabulary, and greedy decoding picks the token with the largest logit. One
way a change at the boundary can alter the next token is by letting the
second-largest logit overtake the largest. At the replayed activation, let
\(\gamma\) be the second-largest logit minus the largest. It is negative
while the largest stays on top. Let \(\mathbf{u}\) be the gradient of
\(\gamma\) with respect to the boundary activation. To first order, adding a
residual \(\mathbf{E}\) raises \(\gamma\) by
\(\mathbf{u}^{\top}\mathrm{vec}(\mathbf{E})\), so this inner product
measures how far the residual closes the gap between the two logits. The \emph{joint
full-check attack} maximizes this first-order objective subject to all
three test statistics,
\begin{equation}
	\max_{\mathbf{E}}\;
	\mathbf{u}^{\top}\mathrm{vec}(\mathbf{E})
	\quad\text{s.t.}\quad
	g_i(\mathbf{E})\le 0.99\,\tau_i,\quad i=1,2,3,
	\label{eq:full-attack}
\end{equation}
where \(g_1,g_2,g_3\) are the relative \(\ell_2\) norm, scaled maximum
entry, and whitened energy, respectively. The factor 0.99 keeps each
statistic 1\% below its tolerance, so numerical error cannot get the attack
rejected. The constraints are convex, so the optimum is global for
the linearized logit gap. We also solve Eq.~\eqref{eq:full-attack} with
only one constraint at a time, to measure the effect of each statistic alone;
Section~\ref{subsec:headroom} reports the results.

Every residual that passes the full check must also meet the relative
\(\ell_2\) constraint. Dropping the other two constraints can only enlarge
the set of admissible residuals, so keeping just this one gives a
closed-form upper bound that applies even to residuals the solver never
finds.

\begin{proposition}[Bound on logit gap closure]
\label{prop:bounded}
Let \(\mathbf{H}\) be the replayed boundary activation, and let a full
check accept a residual \(\mathbf{E}\) only if its relative \(\ell_2\) norm
\(g_1(\mathbf{E})=\lVert\mathbf{E}\rVert_F/\lVert\mathbf{H}\rVert_F\) is at
most the tolerance \(\tau_1\), that is,
\(\lVert\mathbf{E}\rVert_F\le\tau_1\lVert\mathbf{H}\rVert_F\).
Then every accepted residual satisfies, to first order,
\begin{equation}
	\label{eq:gap-bound}
	\mathbf{u}^{\top}\mathrm{vec}(\mathbf{E})
	\;\le\;
	\tau_1\,\lVert\mathbf{H}\rVert_F\,\lVert\mathbf{u}\rVert_2 .
\end{equation}
In particular, no accepted residual closes the gap between the two leading
logits by more than
\(\tau_1\lVert\mathbf{H}\rVert_F\lVert\mathbf{u}\rVert_2\), to first order.
\end{proposition}

Equation~\eqref{eq:gap-bound} follows from Cauchy--Schwarz. Of the three
factors in the bound, the activation norm \(\lVert\mathbf{H}\rVert_F\) sets
the scale and the gradient norm \(\lVert\mathbf{u}\rVert_2\) measures how
sensitive the gap is to a change at that boundary, but neither depends on the
verifier's choices; only the tolerance \(\tau_1\), calibrated on honest
drift, depends on precision. The bound is linear in
\(\tau_1\): for the same activation and gradient, widening the tolerance by a
given factor raises the bound by exactly that factor. Reading every entry
therefore does not by itself keep the bound small; the width of the
tolerance does. The bound is in logit units, and
Section~\ref{subsec:headroom} compares the logit shift itself with \(h_0\).

\subsection{Headroom}
\label{subsec:headroom}

\begin{table}[t]
	\centering
	\caption{Headroom of the joint full-check attack under split-rule
		tolerances. The largest and median logit shifts are given as fractions
		of \(h_0\) over prompts with a solution. The observed maximum
		bounds the attainable maximum from below.}
	\label{tab:headroom}
	\scriptsize
	\setlength{\tabcolsep}{4pt}
	\begin{tabular}{@{}llrrr@{}}
		\toprule
		Model & Pair (verifier / provider) & Largest & Median & Solved \\
		\midrule
		Qwen3-8B    & M4 FP32 / RTX 3090 FP32 & 0.0164 & 0.003 & 243 / 260 \\
		Qwen3-8B    & M4 BF16 / RTX 3090 FP32 & 111.3 & 20.6 & 259 / 260 \\
		Qwen3-8B    & M4 BF16 / RTX 3090 BF16 & 45.5 & 8.3 & 240 / 260 \\
		Qwen3-8B    & M4 BF16 / RTX 6000 BF16 & 46.4 & 8.1 & 180 / 260 \\
		Gemma 4 E4B & M4 FP32 / RTX 3090 FP32 & 0.0015 & 0.0009 & 259 / 260 \\
		Gemma 4 E4B & RTX 3090 BF16 / RTX 6000 BF16 & 10.9 & 6.8 & 259 / 260 \\
		Gemma 4 E4B & M4 BF16 / RTX 3090 BF16 & 8.3 & 4.9 & 256 / 260 \\
		Qwen3-0.6B  & M4 FP32 / RTX 6000 FP32 & 0.0075 & 0.0034 & 517 / 520 \\
		Qwen3-0.6B  & M4 BF16 / RTX 6000 FP32 & 65.0 & 27.0 & 456 / 520 \\
		\bottomrule
	\end{tabular}
\end{table}

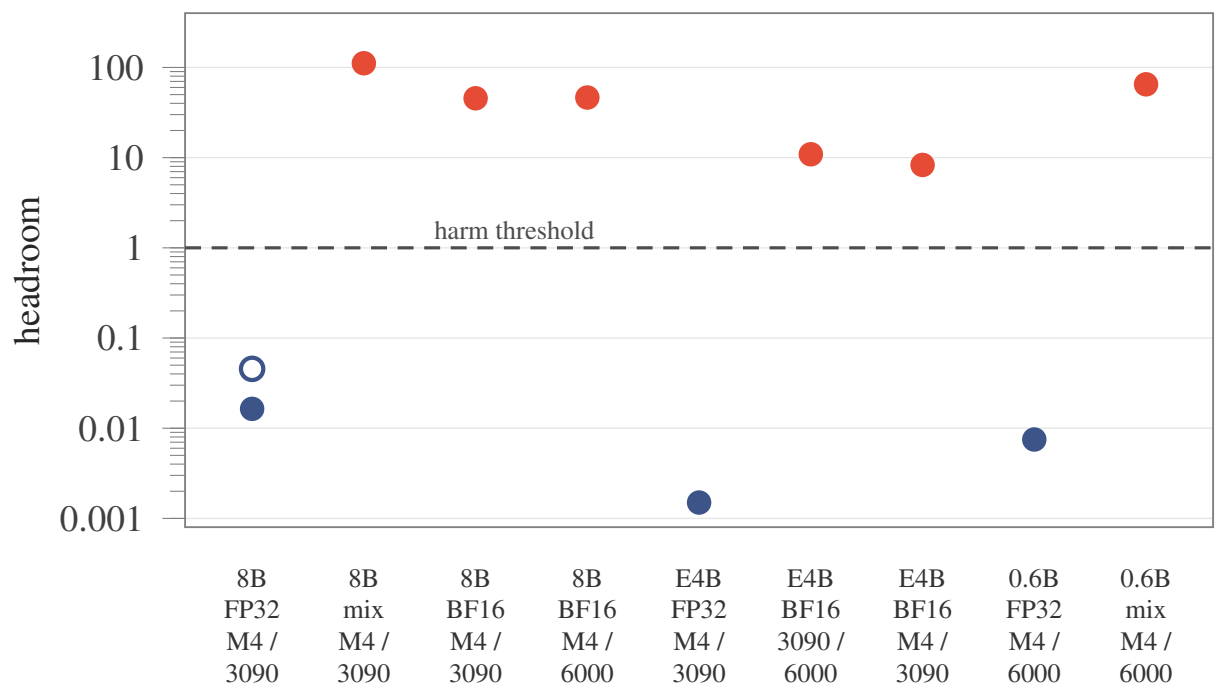
\begin{figure}[t]
	\centering
	\begin{tikzpicture}
\begin{axis}[
	scale only axis,width=6.8cm,height=3.4cm,
	ymode=log,ymin=0.0008,ymax=400,
	xmin=0.4,xmax=9.6,
	xtick={1,...,9},
	xticklabels={{8B\\FP32\\M4 /\\3090},{8B\\mix\\M4 /\\3090},{8B\\BF16\\M4 /\\3090},
		{8B\\BF16\\M4 /\\6000},{E4B\\FP32\\M4 /\\3090},{E4B\\BF16\\3090 /\\6000},{E4B\\BF16\\M4 /\\3090},
		{0.6B\\FP32\\M4 /\\6000},{0.6B\\mix\\M4 /\\6000}},
	x tick label style={font=\tiny,align=center,text=black!80},
	ytick={0.001,0.01,0.1,1,10,100},yticklabels={0.001,0.01,0.1,1,10,100},
	y tick label style={font=\scriptsize,text=black!75},
	ylabel={headroom},ylabel style={font=\scriptsize,text=black!85,yshift=-3pt},
	axis line style={draw=black!50,line width=0.35pt},
	ymajorgrids,major grid style={draw=black!10,line width=0.25pt},
	xtick style={draw=none},tick align=outside,tick pos=left,
	clip=false,
]
\addplot[black!70,line width=0.6pt,densely dashed,domain=0.4:9.6,samples=2] {1};
\node[anchor=south west,font=\tiny,text=black!70,inner sep=1.5pt]
	at (axis cs:2.55,1) {harm threshold};
\addplot[only marks,mark=*,mark size=2.1pt,color=seamInk] coordinates {(1,0.0164) (5,0.0015) (8,0.0075)};
\addplot[only marks,mark=o,mark size=2.1pt,color=seamInk,thick] coordinates {(1,0.0455)};
\addplot[only marks,mark=*,mark size=2.1pt,color=seamAcc] coordinates {(2,111.3) (3,45.5) (4,46.4) (6,10.9) (7,8.3) (9,65.0)};
\end{axis}
\end{tikzpicture}
	\caption{Headroom of the joint full-check attack for each pair of
		Table~\ref{tab:headroom}, on a log scale. Dark markers: FP32 pairs; light
		markers: BF16 and mixed pairs. The hollow marker is the strongest
		single-statistic attack (Qwen3-8B FP32 only).
		Pairs use the M4, RTX 3090, and RTX 6000, verifier first.}
	\label{fig:headroom}
\end{figure}

\harmrev{The attack optimizes the gap \(\gamma\), whereas we measure
harm by the logit shift \(h(\mathbf{z},\mathbf{z}')\) across the
vocabulary (\compactrev{Section~\ref{subsec:adversary}}).} The gap depends only
on the two leading entries of \(\mathbf{z}\), so a small shift
that moves them toward each other can reverse their order, while a large
shift that moves all entries alike, or only low-ranked ones, can leave the
order intact.

\harmrev{To see how large a shift the attack achieves, we solve
Eq.~\eqref{eq:full-attack} for each prompt. We inject each feasible
solution at the last boundary and measure the resulting logit shift. For a given attack and device pair, we define
\emph{headroom} as the largest observed shift divided by \(h_0\).
Algorithm~\ref{alg:headroom} in Appendix~\ref{app:honest-drift} gives
the procedure. A value above one establishes that a harmful perturbation
passed. Since the attack optimizes the gap, a different residual that
passes the same check could shift the logits further. The headroom we
observe is therefore a lower bound on the largest ratio an attacker
could attain.}

Figure~\ref{fig:headroom} compares headroom in FP32 and in BF16 or mixed
precision, and Table~\ref{tab:headroom} reports the values and solver
coverage. For the joint full-check attack in FP32, headroom is \(1/61\) on
Qwen3-8B, \(1/675\) on Gemma 4 E4B, and \(1/134\) on Qwen3-0.6B. In BF16 or
mixed precision, it ranges from 8 to 111. The same attack therefore stays far
below the harm threshold in FP32 but far above it in the other precisions. On
Qwen3-8B in FP32, the largest observed shift is \(1.8\times10^{-4}\), or
\(h_0/61\). Optimizing against a single statistic raises it to as much as
\(4.89\times10^{-4}\), about \(h_0/22\), but the resulting perturbation fails
the full check, so the other two statistics do constrain the attack.

Because the attack optimizes the gap rather than the shift, the small
observed headroom in FP32 might understate what a shift-based objective could
reach. On Qwen3-8B we therefore evaluated the first-order approximation to
the logit shift itself, separately from the gap objective in
Proposition~\ref{prop:bounded}. At the attack solutions, the predicted and
observed shifts agree to four digits. Using the relative \(\ell_2\)
constraint alone, the upper bound on the first-order logit shift across 260
prompts was about \(h_0/29\). Dropping the other two constraints only
loosens this bound, which nevertheless stays below the threshold. For the
other two models our evidence is empirical.

\section{\rev{From Findings to an Audit Protocol}}
\label{sec:design}

\begin{figure*}[t]
	\centering
	\tikzset{
  seam/verifier/.pic={ %
    \path[fill=seamAcc!75!black,draw=seamAcc,rounded corners=1.8pt] (26,6) rectangle (77,94);
    \path[fill=seamAcc,draw=seamAcc!70!black,rounded corners=1.8pt] (20,9) rectangle (71,97);
    \path[fill=white,rounded corners=0.8pt] (25,20) rectangle (66,85);
    \foreach \y/\w in {68/26,53/22,38/17}
      \path[fill=seamAcc!60,rounded corners=0.5pt] (32,\y) rectangle ++(\w,5);
    \draw[fill=seamAcc,draw=seamAcc!70!black] (75,24) circle (21);
    \begin{scope}[shift={(75,24)}]
      \foreach \a in {0,45,...,315} \path[fill=white,rotate=\a] (-3,10) rectangle (3,16);
      \fill[white] (0,0) circle (12); \fill[seamAcc] (0,0) circle (6);
    \end{scope}
  },
  seam/requester/.pic={
    \colorlet{biocol}{seamGray}
    \begin{scope}[shift={(50,12)},scale=1.75]\pic{bio/person};\end{scope}
  },
}
\newcommand{\SeamPic}[2]{\resizebox{!}{#2}{\begin{tikzpicture}[x=0.1mm,y=0.1mm,line width=0.4pt,
  line join=round,line cap=round,every pic/.style={transform shape}]
  \path[use as bounding box] (0,0) rectangle (100,100); \pic{#1};\end{tikzpicture}}}
\begin{tikzpicture}[x=1cm,y=1cm,font=\scriptsize,
  >={Latex[round,length=3.6pt,width=3.3pt]},
  nohyph/.style={execute at begin node={\hyphenpenalty=10000\exhyphenpenalty=10000}},
  lane/.style={rounded corners=5pt,line width=0.45pt},
  card/.style={nohyph,draw=black!20,line width=0.45pt,rounded corners=3pt,fill=white,
    align=center,inner xsep=3pt,inner ysep=2pt,font=\scriptsize},
  prov/.style={nohyph,draw=seamInk!55,line width=0.5pt,rounded corners=3pt,fill=white,
    minimum width=1.32cm,minimum height=0.78cm,inner sep=1pt},
  flow/.style={->,line width=0.6pt,draw=black!70,rounded corners=2.5pt},
  rec/.style={-{Implies},double,double distance=1.15pt,line width=0.45pt,draw=seamLed!90!black,
    double=white,rounded corners=2.5pt,shorten >=0.4pt},
  then/.style={->,line width=0.45pt,draw=black!45,rounded corners=2.5pt,
    >={Latex[round,length=3pt,width=2.6pt]}},
  aud/.style={->,line width=0.55pt,draw=seamAcc!90!black,densely dashed,rounded corners=2.5pt},
  elab/.style={nohyph,font=\scriptsize,inner sep=1pt,align=center},
  head/.style={nohyph,font=\scriptsize\bfseries,align=center,text height=1.5ex,text depth=0.35ex,
    fill=black!6,draw=black!12,line width=0.4pt,rounded corners=5pt,inner xsep=5pt,inner ysep=2pt},
  badge/.style={circle,fill=black!78,text=white,font=\tiny\bfseries,inner sep=0pt,minimum size=3.1mm},
  rolelab/.style={nohyph,font=\scriptsize,align=center},
]
\newcommand{\ct}{\bfseries}
\def\W{17.60}
\def\xP{3.25}\def\xE{7.35}\def\xD{11.25}\def\xA{14.15}\def\xS{16.68} %
\def\yQ{4.04}\def\yP{3.00}\def\yL{1.83}\def\yV{0.625}                %
\path[lane,fill=seamGray!7,draw=seamGray!35]          (0,3.69) rectangle (\W,4.39);
\path[lane,fill=seamInk!5,draw=seamInk!30]            (0,2.41) rectangle (\W,3.61);
\path[lane,fill=seamLed!8,draw=seamLed!35]            (0,1.31) rectangle (\W,2.35);
\path[lane,fill=seamAcc!5,draw=seamAcc!50,dashed]     (0,0.00) rectangle (\W,1.25);
\foreach \x in {4.55,9.98,12.55,15.75}
  \draw[black!15,line width=0.5pt,dash pattern=on 2pt off 2pt] (\x,0.05)--(\x,4.35);
\node[head] at (\xP,4.72) {\tikz[baseline=-0.6ex]\node[badge]{1};\ Plan};
\node[head] at (\xE,4.72) {\tikz[baseline=-0.6ex]\node[badge]{2};\ Execute and record};
\node[head] at (\xD,4.72) {\tikz[baseline=-0.6ex]\node[badge]{3};\ Audit decision};
\node[head] at (\xA,4.72) {\tikz[baseline=-0.6ex]\node[badge]{4};\ Audit (w.p.\ \(p\))};
\node[head] at (\xS,4.72) {\tikz[baseline=-0.6ex]\node[badge]{5};\ Settle};
\node at (0.34,\yQ) {\SeamPic{seam/requester}{0.46cm}};
\node[rolelab,anchor=west] at (0.62,\yQ) {\textbf{Requester}};
\node at (0.95,\yP+0.30) {\SeamPic{bio/compute}{0.55cm}};
\node[rolelab] at (0.95,\yP-0.34) {\textbf{Providers} \(P_s\)\\(untrusted)};
\node at (0.95,\yL+0.22) {\SeamPic{bio/source}{0.48cm}};
\node[rolelab] at (0.95,\yL-0.27) {\textbf{Ledger} \(\ledger\)};
\node at (0.95,\yV+0.27) {\SeamPic{seam/verifier}{0.52cm}};
\node[rolelab] at (0.95,\yV-0.34) {\textbf{Verifier}};

\node[card,text width=2.25cm] (req) at (\xP,\yQ) {{\ct Submit request}\\input \(x\), plan};
\node[card,text width=1.55cm] (dep) at (2.98,\yP) {{\ct Lock deposits}\\each \(P_s\)\\locks \(d\)};
\node[card,text width=2.25cm] (plan) at (\xP,\yL) {{\ct Plan}\\FP32, \(\tau\), \(p\), \(d\), \(\alg{Hash}(x)\)};
\draw[rec] (req.south-|4.17,0) -- node[right,elab,pos=0.5]{plan} (plan.north-|4.17,0);

\foreach \s/\x in {1/5.45,2/7.35,3/9.25}{
  \node[prov] (P\s) at (\x,\yP+0.05) {};
  \node[inner sep=0pt] at (\x-0.38,\yP+0.05) {\SeamPic{bio/compute}{0.42cm}};
  \node[anchor=west,align=left,inner sep=0pt,font=\scriptsize] at (\x-0.12,\yP+0.05)
    {\(P_{\s}\)\\[-1pt]FP32};
}
\draw[flow] (P1.east) -- node[above,elab]{\(\Hs{1}\)} (P2.west);
\draw[flow] (P2.east) -- node[above,elab]{\(\Hs{2}\)} (P3.west);
\node[card,text width=1.45cm] (ans) at (9.25,\yQ) {{\ct Answer}\\from \(\Hs{3}\)};
\draw[flow] (req.east) -| node[pos=0.25,above,elab]{\(\Hs{0}\)} (P1.north);
\draw[flow] (P3.north) -- (ans.south);
\node[card,text width=4.85cm] (roots) at (\xE,\yL) {{\ct Merkle roots}\\\(\mroot{1}\), \(\mroot{2}\), \(\mroot{3}\); \(P_{s+1}\) checks \(\mroot{s}\) before computing};
\foreach \s in {1,2,3} \draw[rec] (P\s.south) -- (P\s.south|-roots.north);
\begin{scope}[shift={(2.55,\yV)}]
  \path[fill=white,draw=black!15,line width=0.4pt,rounded corners=3pt] (-0.15,-0.42) rectangle (4.95,0.42);
  \draw[flow] (0,0.2) -- (0.55,0.2);    \node[elab,anchor=west] at (0.62,0.2) {activation};
  \draw[rec]  (2.6,0.2) -- (3.15,0.2);  \node[elab,anchor=west] at (3.22,0.2) {write to ledger \(\ledger\)};
  \draw[aud]  (0,-0.2) -- (0.55,-0.2);  \node[elab,anchor=west] at (0.62,-0.2) {only if audited};
  \draw[then] (2.6,-0.2) -- (3.15,-0.2); \node[elab,anchor=west] at (3.22,-0.2) {then / triggers};
\end{scope}
\node[elab,text=seamAcc!80!black,font=\scriptsize\itshape] at (8.72,\yV) {idle unless audited};

\node[card,text width=2.0cm] (coin) at (\xD,\yL) {{\ct Reveal \(b\)}\\audit iff \(\alg{Hash}(b\|\mathit{id})<p\)};
\draw[then] (roots.east) -- (coin.west);

\node[card,text width=2.65cm] (open) at (\xA,\yP) {{\ct Open}\\each \(P_s\) opens \(\Hs{s}\)};
\node[card,text width=2.95cm,draw=seamAcc!65] (rep) at (\xA,\yV) {{\ct Replay and check each \(s\)}\\\(\Href{s}=f_s(\Hs{s-1})\) in FP32\\full check on \(\Hs{s}-\Href{s}\)};
\draw[aud] (coin.south) |- node[pos=0.25,left,elab]{audited} (rep.west);
\draw[aud] (open.south) -- node[right,elab,fill=seamLed!8,pos=0.5]{vs.\ \(\mroot{s}\)} (rep.north);

\node[card,text width=1.4cm] (out) at (\xS,\yL) {{\ct Outcome}};
\node[card,text width=1.4cm] (lose) at (\xS,\yP) {{\ct Fail \(\Rightarrow\)}\\lose \(d\)};
\draw[rec] (rep.east) -| (out.south);
\draw[then] (out.north) -- (lose.south);
\end{tikzpicture}
	\caption{One request through \system with three providers. Columns
	show protocol steps and rows show participants. Each provider records
	a Merkle root after FP32 execution. The next provider verifies the root
	before computing. The audit value \(b\) is revealed only after all
	commitments. On audit, the verifier replays each segment from the
	recorded input and applies the full check. A failed check costs the
	responsible provider the deposit.}
	\label{fig:walkthrough}
\end{figure*}
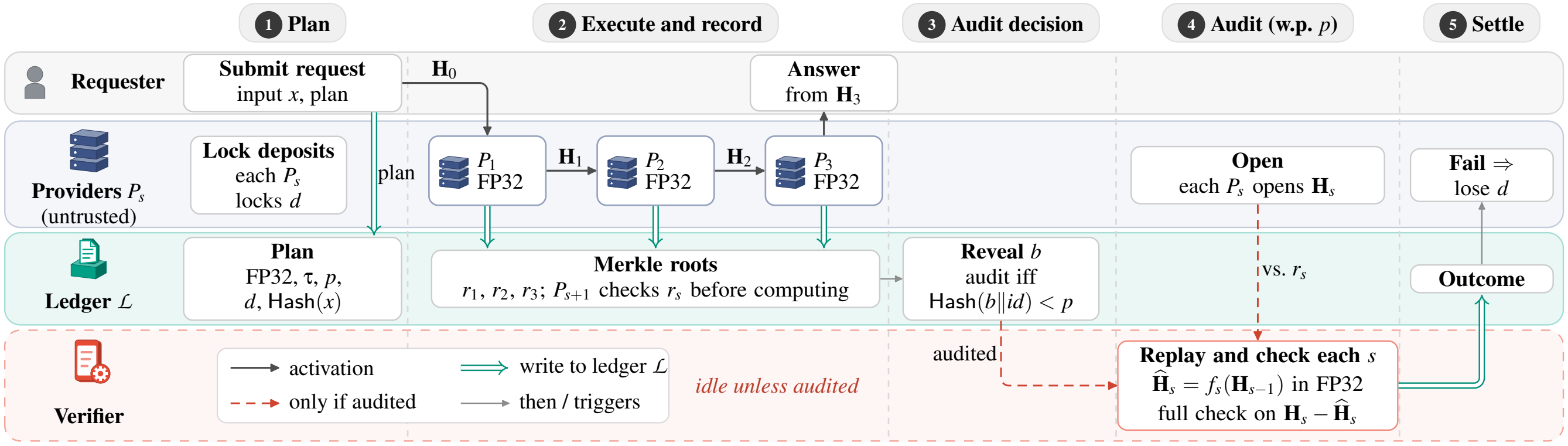

\rev{Sections~\ref{sec:blind} to~\ref{sec:tolerance} found two places to hide:
the blind subspace of a sketch, and the tolerance that a full check must
allow for honest drift, whose width depends on precision. We design \system
to close the first and narrow the second: it checks every entry at every
segment boundary, executes and replays in FP32, and audits only randomly
selected requests.}

\subsection{Requirements}
\label{subsec:requirements}

\system has five requirements. The first two govern what the verifier can
detect. The remaining three govern when to audit and how to attribute a
deviation to a provider. Appendix~\ref{app:necessity} summarizes, for each
requirement, what forces it and what fails without it.

\begin{enumerate}[label=\textbf{R\arabic*},leftmargin=*,itemsep=1pt,parsep=0pt,topsep=2pt]
	\item \textbf{Compare the full activation.} Linear
	sketches leave a blind subspace. Even sampling coordinates after
	commitment can miss harmful sparse perturbations.
	\item \textbf{Use FP32 on both sides.} Our measurements
	show that BF16 on either device can widen the tolerance enough to
	admit harmful perturbations. We require FP32 for both segment
	execution and replay.
	\item \textbf{Commit before the audit decision.}
	Otherwise, a provider can restrict deviations to requests that will
	escape audit.
	\item \textbf{Replay each segment from its recorded input.}
	Replaying only the last segment would treat an upstream perturbation
	as part of the input and leave the responsible provider unchecked.
	\item \textbf{Select audits independently of sketch checks.}
	A provider that evades a sketch check would also avoid any audit
	triggered solely by that check.
\end{enumerate}

Both checks require replay, but the full check also requires storing and
transferring \(T\cdot D\) activation values. For a 16-token prompt on
Qwen3-8B, one FP32 boundary activation occupies 256\,KiB. Transferring
that activation takes 48\,ms over our Wi-Fi link and about 2\,ms at
1\,Gb/s. Replaying one segment takes 16.7\,ms on an RTX 3090 (median).
The audit probability controls how often the verifier pays both costs.

A sketch check can still help catch substituted activations on requests
that would otherwise go unaudited. This optional layer requires replay on
every request, though the verifier can process tokens in parallel during
replay~\cite{ong2025toploc}. Passing a sketch check never exempts a
request from random audit.

\subsection{Protocol}
\label{subsec:protocol}

Figure~\ref{fig:walkthrough} illustrates the five steps of a request. The
same commitment that fixes one provider's output before the audit
decision also authenticates the next provider's input. This lets the
verifier check the two segments independently.

\noindent\textbf{1) Plan.}
The requester or scheduler writes the plan to the ledger \(\ledger\),
specifying FP32 for all untrusted segments and fixing the
full check, tolerances, audit probability \(p\), and deposit \(d\).
Each provider locks \(d\) before receiving any input. The requester
includes a hash of the input in the plan so the verifier can authenticate
the input to the first segment.

\noindent\textbf{2) Execute and record.}
Each provider \(P_s\) computes \(\Hs{s}\) in FP32 and commits to
\(\Hs{s}\) by recording its Merkle root \(\mroot{s}\) on \(\ledger\).
Each leaf covers 32 values. For \(s<S\), \(P_s\) sends \(\Hs{s}\) to
\(P_{s+1}\). Before computing, \(P_{s+1}\) checks the received activation
against \(\mroot{s}\). On a mismatch, \(P_{s+1}\) stops and reports the
discrepancy. By default, providers commit to each new row at every decode
step, so an audit covers the entire generation. A prefill-only commitment
suffices for tasks that return a single token, such as classification,
but leaves subsequent decode steps unchecked.

\noindent\textbf{3) Audit decision.}
After all roots appear on \(\ledger\), the protocol reveals a random
value \(b\) that no provider could predict before commitment. Possible
sources include the hash of a later ledger entry or a value previously
committed by the requester in the plan. The verifier audits the request
if \(\alg{Hash}(b\,\|\,\mathit{id})\) falls below a fraction \(p\) of
the hash range, where \(\mathit{id}\) identifies the request. The
requester may also initiate an audit, and an alarm from the optional
sketch check triggers one automatically. Both triggers supplement the
random draw.

\noindent\textbf{4) Audit.}
For an audited request, every provider opens its full boundary activation
\(\Hs{s}\). The verifier checks each opening against \(\mroot{s}\), replays
\(\Href{s}=f_s(\Hs{s-1})\) in FP32 from the recorded input, and applies the
full check to \(\Es{s}=\Hs{s}-\Href{s}\). Because each replay starts from a
recorded input, the verifier can check segments in any order or distribute
them across machines, and sequential replay needs only one segment in memory.
By default, \system audits all segments of a selected request. When
\(S\cdot p\le1\), the verifier can instead select a request with probability
\(S\cdot p\) and audit one uniformly chosen segment, which spreads the same
replay budget over more requests: each provider still faces audit probability
\(p\) per request, and both policies average \(S\cdot p\) segment replays per
request.

\noindent\textbf{5) Settle.}
A provider forfeits the deposit if the segment fails the full check
or the provider fails to open a valid \(\Hs{s}\). The ledger records the
outcome. Unaudited requests and requests that pass the audit settle
without further action.

\subsection{What \system Guarantees}
\label{subsec:guarantees}

A deviation can go unchecked because the request escapes audit, or pass
even when the audit runs. Table~\ref{tab:guarantees} reports outcomes
conditional on the indicated check running. Knowledge of the draw matters
only for the optional sketch check.

\begin{table}[t]
	\centering
	\caption{Detection outcomes for audited requests. \emph{Evades} means some
	tested attack passed the check while exceeding the harm threshold;
	\emph{No evasion found} means none did. In the first row, \emph{Partly}
	means that sketches catch substituted but not rescaled activations, and
	\emph{Mostly detected} means that every tested precision downgrade is
	caught except one.}
	\label{tab:guarantees}
	\small
	\setlength{\tabcolsep}{3pt}
	\begin{tabular}{@{}>{\raggedright\arraybackslash}p{0.26\linewidth}>{\raggedright\arraybackslash}p{0.21\linewidth}>{\raggedright\arraybackslash}p{0.23\linewidth}>{\raggedright\arraybackslash}p{0.21\linewidth}@{}}
		\toprule
		Provider & Sketch check & Full check, FP32 & Full check, BF16 or mixed \\
		\midrule
		Uninformed (App.~\ref{app:uninformed})
		& Partly & Detected & Mostly detected \\
		Draw-oblivious
		& Evades the coordinate check (Sec.~\ref{sec:attacks}) & No evasion found & Evades \\
		Draw-aware
		& Evades exactly (Sec.~\ref{sec:attacks}) & No evasion found & Evades \\
		Tampers with a segment other than the last
		& Evades & No evasion found on Qwen3-8B & Evades \\
		Colluding providers
		& Evades & Each segment checked separately & Evades \\
		\bottomrule
	\end{tabular}
\end{table}

Under the default policy, suppose one provider alters an activation and
all downstream providers compute faithfully. Since each replay starts
from the recorded input, the downstream replays use the same altered
activation. The verifier can therefore attribute an out-of-tolerance
residual to the segment that produced it. Collusion leaves each segment
subject to the same check, but the argument gives no bound on the
cumulative effect of several perturbations that each stay within
tolerance.

For a deviation that always fails an audit, a provider gaining \(G\) per
attempt expects to lose \(p\,d\) in deposits. Cheating is unprofitable
when \(p\,d>G\). Raising the deposit also raises the cost of false
alarms. An honest provider facing a false-alarm probability \(\alpha\)
per audited segment expects to lose \(p\,\alpha\,d\) per request. Random
audits cost the verifier \(p\) full-model replays per request in
expectation, with only one segment in memory at a time.

\subsection{When FP32 Is Feasible}
\label{subsec:fp32-feasible}

FP32 doubles the memory required for weights relative to BF16. What
matters for R2, however, is whether each assigned segment fits in the
device's GPU memory in FP32. The three Qwen3-8B segments require 11.75,
9.26, and 11.75\,GB of weights. Both the RTX 3090 and the 16\,GiB M4 can
hold any one segment, as detailed in Appendix~\ref{app:memory}. Fitting
the weights leaves little room on the M4. Running the third segment
peaked at 12.3\,GB against a recommended GPU limit of 12.7\,GB. If a
deployment must use BF16, the wider tolerance reduces protection against
informed providers.

Specifying precision also lets the verifier catch a downgrade the
requester could miss from the answer alone. On Qwen3-0.6B under an FP32
plan, all six downgrades to BF16, int8, and 4-bit precision on Apple and
NVIDIA hardware were detected on all 520 prompts. With int8, the next
token was unchanged on 489--495 prompts (Appendix~\ref{app:uninformed}).

\section{Evaluation}
\label{sec:eval}

\rev{Sections~\ref{sec:attacks} and~\ref{sec:tolerance} asked how far a
perturbation can go, and headroom, being a maximum, can be large because of a
single prompt. In this section, we count how often a harmful perturbation
passes the full check over all prompts at each precision, then examine sparse
changes, earlier segments, and decode steps, and finally measure the cost of
recording and replay in a real EXO~\cite{exo_github} pipeline.}

\subsection{Device Pairs and Reporting}
\label{subsec:eval-setup}

\rev{To vary the precision of execution and replay independently of the
hardware, we run Qwen3-8B with the RTX 3090 as provider and the M4 as
verifier. Starting with both devices in BF16, we switch first the provider
and then the verifier to FP32. We also test a second BF16 pair on Qwen3-8B
and extend the comparison to Gemma 4 E4B and Qwen3-0.6B. For the FP32 pair
on Qwen3-0.6B, the RTX 6000 output comes from an earlier run.}

\rev{When the verifier changes the tolerances of the full check, an
informed provider can adjust the perturbation accordingly. We therefore let
the provider choose on each prompt between two variants of the joint
full-check attack, one optimized for the split rule of
Section~\ref{subsec:threshold} and one for the interpolated-quantile rule.
The provider chooses the better variant using only locally available
quantities. The solver leaves a 1\% safety margin, and a BF16 provider
rounds the perturbed activation to BF16 before commitment.}

\rev{We computed the counts with and without the additional sketch check
before choosing the full check alone as our primary measure, since \system
relies on the full check for audits. Both comparisons use the split rule,
and the sketch check uses salt~0. Appendix~\ref{app:thresholds} gives the
results for other \harmrev{calibration rules}, reporting conventions, and salts.}

\subsection{The Full Check Under Each Precision}
\label{subsec:eval-main}

\rev{Table~\ref{tab:main} reports how often a perturbation passes the full
check and shifts the logits beyond \(h_0\). On Qwen3-8B with the RTX 3090
and M4 both in BF16, the joint full-check attack succeeds on 209 of 260
prompts. Switching the provider alone to FP32 still leaves the verifier
replaying in BF16, and the count rises to 258. Only when the verifier also
switches to FP32 does the count fall to zero.}

\rev{The same pattern holds beyond this pair. Across the three models, the
attack succeeds on more than half the prompts on every pair with BF16 on
either device, including 152 of 260 on the second Qwen3-8B pair.
\harmrev{On all three FP32 pairs the count remains zero under every
rule we tested for calibrating the verification tolerances.}}

\rev{To interpret these zeros, it matters which of the two conditions
failed. The FP32 verifier accepted the feasible perturbations, but none
shifted the logits beyond \(h_0\). Whether a smaller shift changes the next
token also depends on how close the two leading logits are. On two of the
520 Qwen3-0.6B prompts, the gap was less than \(10^{-3}\), and a shift
below \(1\%\) of \(h_0\) sufficed to change the 32-token continuation. We
generated these continuations in FP32 on an RTX 3090 standing in for the
RTX 6000.}

\begin{table}[t]
	\centering
	\caption{\rev{Joint full-check attack at the last boundary. Counts require a
last-token logit shift above \(h_0\) and acceptance by the full check. The
last column also requires acceptance by the sketch check at salt~0. We use
the split rule and the better of two variants per prompt.}}
	\label{tab:main}
	\scriptsize
	\setlength{\tabcolsep}{4pt}
	\begin{tabular}{@{}llrr@{}}
		\toprule
		& & \multicolumn{2}{c}{Evade and harm} \\
		\cmidrule(l){3-4}
		Model & Pair (verifier / provider) & Full check & + sketch \\
		\midrule
		Qwen3-8B    & M4 FP32 / RTX 3090 FP32 & \textbf{0 / 260} & 0 / 260 \\
		Qwen3-8B    & M4 BF16 / RTX 3090 FP32 & 258 / 260 & 181 / 260 \\
		Qwen3-8B    & M4 BF16 / RTX 3090 BF16 & 209 / 260 & 177 / 260 \\
		Qwen3-8B    & M4 BF16 / RTX 6000 BF16 & 152 / 260 & 128 / 260 \\
		Gemma 4 E4B & M4 FP32 / RTX 3090 FP32 & \textbf{0 / 260} & 0 / 260 \\
		Gemma 4 E4B & RTX 3090 BF16 / RTX 6000 BF16 & 252 / 260 & 245 / 260 \\
		Gemma 4 E4B & M4 BF16 / RTX 3090 BF16 & 246 / 260 & 246 / 260 \\
		Qwen3-0.6B  & M4 FP32 / RTX 6000 FP32 & \textbf{0 / 520} & 0 / 520 \\
		Qwen3-0.6B  & M4 BF16 / RTX 6000 FP32 & 456 / 520 & 211 / 520 \\
		\bottomrule
	\end{tabular}
\end{table}

\rev{In BF16, even a small change in tolerance can reverse the verdict on
many prompts. On Gemma 4 E4B with the M4 and RTX 3090 in BF16, the scaled
maximum entry lies between 2.6007 and 2.6667 for 132 perturbations. Holding
the perturbations fixed and switching from the interpolated-quantile rule
to the order-statistic rule raises the count from 100 to 250 out of 260 for
the full check alone and from 99 to 247 with the additional sketch check.}

\subsection{Sparse Perturbations}
\label{subsec:eval-sparse}

\rev{Concentrating a perturbation on a few coordinates helps it escape a
random sample but can expose it to the full check, since a single large
entry can raise an alarm. We therefore take the sparse perturbations of
Section~\ref{subsec:attack-oblivious}, constructed from \(k=8\) or \(64\)
coordinates of the last token's row, and vary their relative size \(\rho\)
without tuning the attack to the full check.}

\rev{At every size \(\rho\ge0.005\) we tested, the coordinate check on
Qwen3-8B lets harmful perturbations pass on 232--258 of 260 prompts,
whereas the full check detects every perturbation on every device pair. At
the smaller sizes we tested, from \(\rho=0.0005\) to \(0.003\), the full
check still detects every perturbation in FP32. With BF16 on either device,
however, the wider tolerance for the scaled maximum entry
(Section~\ref{subsec:drift-by-precision}) can admit a perturbation that
shifts the logits beyond \(h_0\).}

\rev{For example, at \(k=64\) and \(\rho=0.001\) on Qwen3-8B, with both the
M4 and RTX 3090 in BF16, the full check detects 41 of 260 perturbations. Of
the 107 that shift the logits beyond \(h_0\), 86 pass. At the same size and
sparsity on the Qwen3-0.6B mixed pair, 209 of 520 perturbations pass and
exceed \(h_0\). Appendix~\ref{app:sparse} gives the full grid for
Qwen3-0.6B.}

\subsection{Earlier Segments and Decode}
\label{subsec:eval-segment}

\rev{At an earlier boundary the verifier still checks the residual locally,
but the remaining segments can amplify or attenuate the effect of the
perturbation on the logits. We therefore apply the joint full-check attack
at the output of the second segment of Qwen3-8B, replay that segment from
its recorded input, and measure the logit shift after the rest of the model
runs. The attack succeeds on 195 of 260 prompts in BF16 and on none in
FP32, where the largest shift is \(h_0/67\).}

\rev{Moving from prefill to decode changes what the verifier compares,
since each decode step adds only one row to the activation. At the decode
step we tested on Qwen3-0.6B, the joint full-check attack succeeds on 350
of 520 prompts in mixed precision and on none in FP32. We did not test
decode on the two larger models.}

\subsection{Cost in a Real Deployment}
\label{subsec:eval-cost}

\rev{The providers must record the activations before they know whether a
request will be audited. We therefore distinguish the cost of recording,
incurred on every request, from the cost of an audit, incurred only after
the requester receives the last token.}

\rev{We run EXO~\cite{exo_github} with 8-bit MLX weights on two devices and
on three (M4 \(\rightarrow\) RTX 6000 \(\rightarrow\) RTX 3090). After
three warm-up requests per condition, we measure 30 requests, each
generating 32 tokens at temperature zero. Table~\ref{tab:cost} reports the
change in latency from the baseline in the same round.}

\begin{table}[t]
	\centering
	\caption{\rev{Timings for 32-token requests on Qwen3-0.6B in EXO, in ms. Recording
costs are median differences from the baseline over 30 requests with 95\%
bootstrap intervals. Audit times exclude replay.}}
	\label{tab:cost}
	\scriptsize
	\setlength{\tabcolsep}{3pt}
	\begin{tabular}{@{}lrr@{}}
		\toprule
		Condition & Two devices & Three devices \\
		\midrule
		Baseline request latency & 851.6 & 1{,}556.3 \\
		Record once after prefill & \(-5.1\) [\(-34.5\), 15.6] & 1.7 [\(-18.8\), 43.7] \\
		Record at every decode step & 92.0 [52.4, 121.6] & 126.6 [100.9, 180.4] \\
		\quad relative to baseline & +10.8\% & +8.1\% \\
		Full-check audit, excluding replay & 165.9 & 165.5 \\
		\bottomrule
	\end{tabular}
\end{table}

\rev{Recording once after prefill adds no measurable latency on either
pipeline, but covering the entire generation requires recording every
decode step. On Qwen3-0.6B, doing so adds 92\,ms (10.8\%) on two devices
and 127\,ms (8.1\%) on three. For the two supplementary splits of Qwen3-4B,
recording every step adds 6.4\% and 13.9\% (Appendix~\ref{app:cost}).}

\rev{On an audited Qwen3-0.6B request, the verifier spends about 166\,ms
fetching the activation, reconstructing the Merkle root, and applying the
full check, excluding replay. Across 1{,}188 requests, all 528 audits and
coordinate challenges returned the expected verdict. The ledger accepted
every record, and the first eight output tokens matched the baseline in
every round.}

\rev{Two features of the deployment limit what we can infer from these
timings. A local log records roots, audit decisions, and outcomes, so the
measurements exclude ledger replication and deposit transfers. Since we use
quantized weights, the timings also leave open the cost of running the
entire pipeline in FP32.}

\section{Discussion and Limitations}
\label{sec:discussion}

\rev{\noindent\textbf{Interpreting the attack counts.} A single success
establishes that a harmful perturbation can pass the check on that prompt,
whereas a failed search leaves open whether another perturbation could
succeed. The BF16 and mixed-precision counts are therefore lower bounds,
and the FP32 zeros depend on the attacks, device pairs, and harm thresholds
we tested. A deployment adding a new pair should measure headroom on that
pair and examine near ties if even one changed token matters.}

\rev{\noindent\textbf{Where we introduce the perturbation.} To model the
provider's control over the submitted activation, our experimental harness
replaces the activation at the checked boundary and runs the remaining
layers on real hardware. We did not mount an attack through an unmodified
runtime. The EXO experiments in Section~\ref{subsec:eval-cost} measure
recording and auditing without adversarial injections.}

\rev{\noindent\textbf{Who can verify a request.} A requester whose GPU
cannot hold the whole model may still be able to verify a request locally.
Since the verifier replays one segment at a time, only the largest segment
needs to fit in GPU memory in FP32. Delegating replay requires trusting a
third party, while replicating the verifier would require an honest
majority and a rule for resolving disagreements near the tolerance.}

\rev{\noindent\textbf{When a segment fits only in BF16.} An audit can still
reveal a silent downgrade in precision. Under a BF16 plan, the verifier
detects and attributes downgrades to int8 or 4-bit precision on every
prompt in all but one configuration. For weight-only int8 on the M4, the
verifier detects the downgrade on 347 of 520 prompts
(Appendix~\ref{app:uninformed}). A provider who deliberately chooses a
perturbation to fit within the BF16 tolerance, however, can evade the same
check. Deterministic and batch-invariant kernels can reduce honest drift on
a single platform~\cite{he2025defeating}. BF16 rounding and differences
across vendors remain, and we have not measured how much these kernels
narrow the tolerance across vendors.}

\rev{\noindent\textbf{Input confidentiality.} Only the first provider and
the verifier need the input text, so the requester can encrypt the prompt
for those two parties. The difficulty is that each subsequent provider must
receive a boundary activation to compute its segment, and the activation
itself can reveal the prompt. Appendix~\ref{app:confidentiality} shows how
much a provider can recover simply by applying the output head to the
activation. Optimization-based inversion can recover prompts with high
fidelity even from deeper layers and in the presence of perturbation
defenses~\cite{qu2025prompt,dong2025depth,luo2025prompt,fan2026serversee}.}

\rev{\noindent\textbf{Scope.} Even if every activation agrees exactly with
replay, the model can still give a wrong answer. Our attack experiments
cover three models of up to 8B parameters from two families, one set of
prompts generated from templates, and two GPU vendors.
Section~\ref{subsec:fp32-feasible} considers device selection only insofar
as each segment must fit in GPU memory in FP32. How a market should assign
segments, set audit probabilities, and choose deposits remains open.}

\section{Related Work}
\label{sec:related}

\rev{\noindent\textbf{Collaborative inference.} In a trusted cluster,
serving systems can optimize batching, memory use, and
scheduling~\cite{yu2022orca,kwon2023vllm,patel2024splitwise,mei2024helix}
on the assumption that each device performs its assigned computation.
Collaborative inference extends model serving to heterogeneous devices with
limited
resources~\cite{hu2022pipeedge,zhao2024hetegen,li2024tpillm,borzunov2023petals,exo_github},
generally retaining this assumption. When the devices belong to independent
providers, decentralized markets can record commitments and settle
payments~\cite{wang2024sok,baranwal2024blockchain,liu2025polylink}, but
settlement still requires a way to tell whether a provider computed its
segment faithfully.}

\rev{\noindent\textbf{Compressed activation checks.} TOPLOC retains the
largest activations to detect substitutions of the model, prompt, or
precision~\cite{ong2025toploc}, while Activation-DiFR compares random
projections~\cite{karvonen2025difr}. Shi et al.~\cite{shi2026hushup} study
whether a provider can end generation early while evading TOPLOC,
Activation-DiFR, TAO, or a statistical monitor. They limit perturbations to
the 90th percentile of honest A100-to-H100 deviation. In BF16, TOPLOC
accepts every attacked run on one model and about half on another. In 10 of
12 settings, none of the checks identifies the malicious provider. These
results leave open how much of the failure would persist if the verifier
compared every entry. By varying both what the verifier measures and the
precision of execution and replay, we can separate the effect of the blind
subspace from that of honest drift.}

\rev{In exact arithmetic, compressed comparisons appear in Freivalds'
algorithm~\cite{freivalds1977probabilistic} and uncheatable
computation~\cite{golle2001uncheatable}. For sharded inference, VeriLLM
re-executes a shard in full and uses a verifiable random function to select
entries for comparison after the provider commits~\cite{wang2025verillm}.
This order prevents the provider from choosing entries known to be absent
from the sample, but as Section~\ref{subsec:attack-oblivious} shows, a
sparse perturbation can still escape the sample.}

\rev{\noindent\textbf{Full and per-operator checks.} Cihangiroglu and
Nocera compare each segment's activations with an FP32 reference on canary
queries using the relative \(\ell_2\)
norm~\cite{cihangiroglu2026integrity}. Their evaluation simulates FP16
noise and leaves adaptive attacks untested. TAO verifies individual
operators under numerical tolerances~\cite{yao2026tao}. With unmodified
FP32 kernels on several generations of NVIDIA GPUs, TAO reports near-zero
success for adaptive attacks against a single provider. By varying
precision on the same M4 and RTX 3090, we find that even a full comparison
can admit harmful changes when either device uses BF16.}

\rev{Interactive proofs, trusted execution, and zero-knowledge proofs offer
stronger verification
guarantees~\cite{ghodsi2017safetynets,tramer2019slalom,sun2024zkllm,ivanov2025dsperse,peng2025survey},
with costs in proof generation, circuit size, or trusted hardware. With
replay, the verifier repeats the computation on selected requests. How
often the verifier does so determines the expected cost, while honest drift
limits what the comparison can establish.}

\rev{\noindent\textbf{Optimistic verification and audits.} Refereed
games~\cite{feige1997making,canetti2011practical} and optimistic
rollups~\cite{teutsch2019truebit,kalodner2018arbitrum,optimism_fault_dispute_spec}
motivate deferring verification while a deposit is at stake. The difficulty
in applying this idea to sharded inference is that even an honest provider
can lose a deposit if the verifier treats every disagreement as evidence of
misconduct. In \system, the parties therefore agree in advance on the
precision of execution and replay, and the verifier calibrates the full
check on honest runs.}

\section{Conclusion}
\label{sec:conclusion}

\rev{We set out to understand how a provider can alter the output of a
sharded LLM even when a verifier replays the provider's segment and accepts
the result. We first showed how a provider who knows the projection
directions can perturb the activation within the blind subspace of a linear
sketch, shifting the output logits while preserving every projection. When
we instead sampled coordinates after the provider committed, we found that
the sample could still miss sparse perturbations large enough to harm the
output.}

\rev{To see whether eliminating the blind subspace would suffice, we
compared full activations while varying the precision of execution and
replay. When either device used BF16, we could exploit the tolerance for
honest drift to shift the logits beyond the harm threshold while passing
the full check. The attack succeeded on more than half the prompts on every
such pair we tested. When both devices used FP32, we found no such
perturbation on any of the three models.}

\rev{These findings led us to reconsider what the verifier should sample.
In \system, we require FP32 for execution and replay, and we select
requests for audit at random after all providers have committed. By
sampling entire requests, we can limit how often the verifier replays the
model while still comparing every entry at every boundary of each audited
request.}

\begingroup\sloppy
\bibliographystyle{plain}
\bibliography{bibtex/bib/IEEEabrv,bibtex/bib/mybib}
\endgroup

\appendix

\section{Uninformed Changes}
\label{app:uninformed}

\rev{A provider may lower the precision of a segment to save work without
knowing how the verifier checks the result. If the next token stays the
same, the requester may have little reason to suspect a downgrade. We
therefore examined how often the verifier detects deviations by an
uninformed provider, the first case in Table~\ref{tab:guarantees}.}

\rev{\noindent\textbf{Silent precision downgrades.} We split Qwen3-0.6B into
three segments and let the first provider run at a lower precision than the
plan specifies. The two downstream providers compute their segments
faithfully on the activations they receive. We run the first segment in
BF16, int8, and 4-bit precision on both the M4 and the RTX~6000, using Apple
Metal on the M4 and bitsandbytes for int8 and 4-bit NF4 on the RTX~6000. The
verifier replays each segment at the agreed precision and checks the full
activation at each boundary on all 520 evaluation prompts.}

\rev{These experiments preceded the split rule of
Section~\ref{subsec:threshold}. We used a single statistic at each boundary,
the \(\ell_2\) norm of the residual divided by the norm of the provider's
activation. In the main experiments we use the norm of the replayed
activation in the denominator. We calibrated each boundary separately for a
1\% false-alarm rate, so an honest request could raise an alarm at any of
three boundaries. For either first provider, the verifier raised a false
alarm on 16 of 520 honest requests under the FP32 plan and 10 of 520 under
the BF16 plan. Table~\ref{tab:app-downgrade} reports the detection counts
and false alarms for both plans.}

\rev{Under the FP32 plan we detected every downgrade on every prompt. Under
the BF16 plan we found one exception. When the M4 used weight-only int8, the
verifier detected the downgrade on only 347 of 520 prompts. To understand
why this configuration was harder to detect, we examined the first token's
row and found an entry close to 6000. Differences in BF16 rounding at this
entry widened the tolerance by a factor of about 25. Checking the first row
separately raised the detection count to 520. Since we chose this test after
examining the results, the improvement needs confirmation on new prompts.}

\rev{To see whether the requester could detect the same downgrade from the
output alone, we compared the most likely next tokens. After a switch to
int8, the next token remained unchanged on 489--495 of 520 prompts, close to
the 500 prompts on which two honest BF16 devices agreed. We have not tested
other weight-only methods such as GPTQ and AWQ.}

\rev{\noindent\textbf{Substituted and rescaled outputs.} In an earlier
experiment we asked whether a sketch check that detects a substituted
activation would also detect a change in scale. On six device pairs with 200
prompts each, we substituted an activation from a different prompt, from a
different segment, or from a run that skipped a layer. Projection checks
comparing 4, 8, or 16 directions per token by cosine similarity detected
every substitution. Depending on the device pair, coordinate checks detected
51--100\% of substitutions when sampling 16 entries and 80--100\% when
sampling 64.}

\rev{Multiplying the activation by 1.15 preserves the direction of every
projection, so cosine similarity is insensitive to the rescaling. The
projection checks detected at most 6\% of these changes, even though the
relative \(\ell_2\) norm of the residual was 15\%, about five times the 99th
percentile of honest whole-model drift on Qwen3-0.6B in mixed precision
(3.22\%). The coordinate checks detected 22--100\% of the changes with 16
entries and 82--100\% with 64. The device pairs in this earlier experiment
differ from those in Section~\ref{subsec:eval-setup}, and we recorded no
model outputs from which to assess harm.}

\begin{table}[!t]
	\centering
	\caption{\rev{Silent downgrades by the first provider on Qwen3-0.6B. Each
count is out of 520 prompts. A dash marks a precision allowed by the plan.
In the last row the two counts correspond to an honest first provider on the
RTX~6000 and the M4, respectively.}}
	\label{tab:app-downgrade}
	\small
	\begin{tabular}{@{}lcc@{}}
		\toprule
		First provider runs & Plan: FP32 & Plan: BF16 \\
		\midrule
		RTX 6000, BF16 & 520 & -- \\
		M4, BF16 & 520 & -- \\
		RTX 6000, int8 (bitsandbytes) & 520 & 520 \\
		RTX 6000, 4-bit NF4 & 520 & 520 \\
		M4, int8 (Metal) & 520 & 347 \\
		M4, 4-bit (Metal) & 520 & 520 \\
		\midrule
		Honest false alarms & 16 / 16 & 10 / 10 \\
		\bottomrule
	\end{tabular}
\end{table}

\section{Experimental Setup and Reproducibility}
\label{app:setup}

\rev{\noindent\textbf{Models and prompts.} We used snapshots
\texttt{c1899de2} of Qwen3-0.6B and \texttt{b968826d} of Qwen3-8B. The
SHA-256 digest of the Qwen3-0.6B weights begins with \texttt{f47f7117}. We
did not record the upstream snapshot for Gemma 4 E4B, so we identify the
weights of its third segment by the SHA-256 prefix \texttt{a72c6cd4}.}

\rev{We generated English technical prompts from templates covering 24
topics in four families, with 10 task prefixes and 10 answer templates. For
each model, we used 200 prompts for calibration and 520 for evaluation. The
generator enumerated the combinations in a fixed order and assigned the
earliest ones to calibration. As a result, one topic family accounts for
only 14 of the 200 calibration prompts but 155 of the 520 evaluation
prompts. The evaluation prompts therefore need not be exchangeable with
those used for calibration.}

\rev{For the attacks on Qwen3-8B we used 260 evaluation prompts, drawing 200
with seed 20261110 and another 60 with seed 20261121. We used no public
dataset, personal data, or restricted data, and we sent no prompts to
third-party inference services.}

\rev{\noindent\textbf{Attacks.} Our experimental harness injects each
perturbation at the boundary under test and runs the remaining layers and
the output head on the verifier's device. \harmrev{We compute the
relative logit shift in float64.} For the joint full-check attack, we solve
Eq.~\eqref{eq:full-attack} without further tuning, leaving a 1\% margin on
each tolerance. A BF16 provider rounds the continuous solution to BF16 once.
Since the solver does not account for rounding, the submitted activation can
fail the check even when the continuous solution satisfies all three
constraints. The counts therefore describe what our solver achieved and
place no upper bound on what another attack could achieve.}

\rev{\noindent\textbf{Blind fraction.} To determine whether the measurements
in the combined sketch check of Section~\ref{sec:attacks} are linearly
independent, we stack the measurement vectors as the rows of
\(\mathbf{A}\in\mathbb{R}^{m\times TD}\) and compute the rank numerically.
On each model the rank equals the number of rows \(m=Td+1\), so the blind
subspace has dimension \(TD-m\). For a 12-token prompt on Qwen3-0.6B, the
blind fraction is 0.99601. The corresponding fractions are 0.998413 for a
16-token prompt on Gemma 4 E4B and 0.999007 for a 15-token prompt on
Qwen3-8B.}

\rev{\noindent\textbf{Deployment.} We ran EXO~\cite{exo_github} with the
original 8-bit MLX weights and grouped 32 activation values into each Merkle
leaf. For each condition we ran three warm-up rounds and 30 measured rounds,
generating 32 tokens per request at temperature zero. To account for
variation across rounds, we subtracted the baseline latency in each round
before taking the median. We obtained 95\% bootstrap intervals from 10{,}000
resamples with seed 20261120. Changing the resampling scheme moved some
endpoints by as much as 29\,ms, so we interpret the intervals only to the
nearest millisecond.}

\rev{\noindent\textbf{Reproducing the measurements.} Given the recorded
activations, we can recompute the attack results and thresholds without
specialized hardware. Recording the activations again requires the devices,
backends, and precisions used in Section~\ref{subsec:eval-setup}. The
latency measurements also depend on the machines running the pipeline.}

\section{\rev{Calibration and Attack Counts}}
\label{app:thresholds}

\rev{Changing a tolerance can affect an attack count in two ways. The
verifier may reach a different decision on the same activation, and a
provider who knows the new tolerance may submit a different activation. We
first describe how we calibrate the verifier on honest runs and then
separate these two effects in the attack results.}

\rev{\noindent\textbf{Calibrating the check.} The
\emph{interpolated-quantile rule} estimates the 0.99 quantile by linear
interpolation among the 200 calibration values, close to the 198th value in
sorted order. Although this rule uses all 200 prompts, it gives no
finite-sample guarantee. The \emph{order-statistic rule} instead takes the
199th value. For a single statistic with no fitted parameters, such as the
relative \(\ell_2\) norm, an exchangeable test prompt then raises a false
alarm with probability at most \(2/201\). The bound does not extend to the
union of three tests or to a combined sketch check whose weights were fitted
on the same prompts.}

\rev{To calibrate the decision that the verifier actually makes, we use the
\emph{split rule} of Section~\ref{subsec:threshold}. A pre-registered seed
divides the calibration prompts into two groups of 100. We fit the
per-channel scales and individual tolerances on the first group, then
calibrate the combined decision on the second. Under exchangeability, the
expected false-alarm probability is at most \(1/101\). Since the calibration
and evaluation prompts differ in topic mix (Appendix~\ref{app:setup}), we
also measure false alarms directly.}

\begin{table}[!t]
	\centering
	\caption{\rev{False alarms on 520 honest Qwen3-0.6B prompts with a BF16
verifier and an FP32 provider. The five counts for the combined sketch check
correspond to salts 0 through 4.}}
	\label{tab:app-fpr}
	\scriptsize
	\setlength{\tabcolsep}{4pt}
	\begin{tabular}{@{}lll@{}}
		\toprule
		Rule & Full check & Combined sketch, salts 0--4 \\
		\midrule
		Order stat.\ (199th) & 14 & 3, 6, 4, 6, 7 \\
		Split (\(100+100\))     & 6  & 8, 9, 10, 9, 27 \\
		\bottomrule
	\end{tabular}
\end{table}

\begin{table*}[!t]
	\centering
	\caption{\rev{Joint full-check attack at the last boundary. Counts require
acceptance by both checks at salt~0 and a logit shift above \(h_0\), out of
260 prompts per pair (520 for Qwen3-0.6B). A BF16 provider rounds the
solution before submitting it. For the pairs shown, the last column
reproduces the results with the additional sketch check in
Table~\ref{tab:main}.}}
	\label{tab:app-conventions}
	\scriptsize
	\setlength{\tabcolsep}{5pt}
	\begin{tabular}{@{}llrrrrrrr@{}}
		\toprule
		& & Interp. & \multicolumn{2}{c}{Order statistic} &
		\multicolumn{2}{c}{Split} & \multicolumn{2}{c}{Better of two} \\
		\cmidrule(lr){4-5}\cmidrule(lr){6-7}\cmidrule(lr){8-9}
		Model & Pair (verifier / provider) & quantile & non-adapt. & adapt. &
		non-adapt. & adapt. & order stat. & split \\
		\midrule
		Qwen3-8B    & M4 FP32 / RTX 3090 FP32       & 0   & 0   & 0   & 0   & 0   & 0   & \textbf{0} \\
		Qwen3-8B    & M4 BF16 / RTX 3090 FP32       & 129 & 129 & 130 & 3   & 181 & 130 & 181 \\
		Qwen3-8B    & M4 BF16 / RTX 3090 BF16       & 196 & 209 & 197 & 155 & 155 & 211 & 177 \\
		Qwen3-8B    & M4 BF16 / RTX 6000 BF16       & 139 & 152 & 122 & 47  & 124 & 143 & 128 \\
		Gemma 4 E4B & RTX 3090 BF16 / RTX 6000 BF16 & 188 & 247 & 176 & 246 & 23  & 249 & 245 \\
		Gemma 4 E4B & M4 BF16 / RTX 3090 BF16       & 99  & 247 & 196 & 244 & 55  & 249 & 246 \\
		Qwen3-0.6B  & M4 BF16 / RTX 6000 FP32       & 234 & 235 & 233 & 165 & 211 & 233 & 211 \\
		\bottomrule
	\end{tabular}
\end{table*}

\begin{table*}[!tbp]
	\centering
	\caption{\rev{The same attacks as in Table~\ref{tab:app-conventions}, with
only the full check applied. For the pairs shown, the last column reproduces
the full-check results in Table~\ref{tab:main}.}}
	\label{tab:app-conventions-full}
	\scriptsize
	\setlength{\tabcolsep}{5pt}
	\begin{tabular}{@{}llrrrrrrr@{}}
		\toprule
		& & Interp. & \multicolumn{2}{c}{Order statistic} &
		\multicolumn{2}{c}{Split} & \multicolumn{2}{c}{Better of two} \\
		\cmidrule(lr){4-5}\cmidrule(lr){6-7}\cmidrule(lr){8-9}
		Model & Pair (verifier / provider) & quantile & non-adapt. & adapt. &
		non-adapt. & adapt. & order stat. & split \\
		\midrule
		Qwen3-8B    & M4 FP32 / RTX 3090 FP32       & 0   & 0   & 0   & 0   & 0   & 0   & \textbf{0} \\
		Qwen3-8B    & M4 BF16 / RTX 3090 FP32       & 225 & 225 & 228 & 3   & 258 & 228 & 258 \\
		Qwen3-8B    & M4 BF16 / RTX 3090 BF16       & 220 & 232 & 218 & 175 & 185 & 233 & 209 \\
		Qwen3-8B    & M4 BF16 / RTX 6000 BF16       & 159 & 174 & 151 & 54  & 148 & 174 & 152 \\
		Gemma 4 E4B & RTX 3090 BF16 / RTX 6000 BF16 & 191 & 252 & 179 & 252 & 24  & 254 & 252 \\
		Gemma 4 E4B & M4 BF16 / RTX 3090 BF16       & 100 & 250 & 197 & 244 & 55  & 250 & 246 \\
		Qwen3-0.6B  & M4 BF16 / RTX 6000 FP32       & 454 & 454 & 455 & 299 & 456 & 455 & 456 \\
		\bottomrule
	\end{tabular}
\end{table*}

\rev{Table~\ref{tab:app-fpr} shows how often the verifier raises an alarm on
520 honest prompts on the mixed-precision Qwen3-0.6B pair. Moving from the
order-statistic rule to the split rule reduces the number of alarms from 14
to 6 for the full check. For the combined sketch check, however, the split
rule yields 8 to 10 alarms for four of the five salts and 27 for the fifth.
An expected false-alarm bound under exchangeability would not guarantee the
same rate for each calibration draw.}

\rev{\noindent\textbf{Combining the sketch statistics.} An unusually low
false-alarm count can also be misleading. When we combined the coordinate
and projection statistics by rank on the Qwen3-0.6B FP32 pair with a fixed
sampling seed, the split rule set the threshold at the largest possible
combined rank score. Since the verifier raises an alarm only when the score
exceeds the threshold, no input could trigger an alarm. We therefore divide
each statistic by its individual tolerance and calibrate the maximum of the
two ratios. This score can exceed the largest value seen during
calibration.}

\rev{\noindent\textbf{Counting successful attacks.} To isolate the effect of
changing the verifier's decision, we first keep the perturbations optimized
for the interpolated-quantile rule and evaluate them under each new rule.
This gives the \emph{non-adaptive} count. For the \emph{adaptive} count we
let the provider optimize the perturbation again under the new rule.
Finally, for the \emph{better-of-two} count in Table~\ref{tab:main}, the
provider chooses between the original and re-optimized variants on each
prompt using only locally available quantities.}

\rev{In both comparisons we require the last-token logit shift to exceed
\(h_0\). Table~\ref{tab:app-conventions} reports how often the perturbation
also passes both the full check and the combined sketch check at salt~0.
Table~\ref{tab:app-conventions-full} reports the corresponding counts when
the verifier applies only the full check, so the choice of salt no longer
affects the result.}

\rev{\noindent\textbf{Why re-optimizing can lower the count.} On Gemma 4 E4B
with the RTX 3090 and RTX 6000 in BF16, the split rule gives a particularly
striking result. Of 260 prompts, 252 count as successes against the full
check when the provider keeps the original perturbations, but only 24 do
when the provider re-optimizes. To understand the drop, we examined the
continuous solutions before the provider rounded them to BF16. Of the 259
solutions that satisfied all three constraints, 235 exceeded at least one
tolerance after rounding. The lower count therefore reflects the way our
solver handles rounding.}

\rev{To separate the effect of rounding from that of the threshold rule, we
also evaluated the continuous solutions without BF16 rounding, retaining the
additional sketch check at salt~0. On Qwen3-8B the adaptive counts under the
order-statistic and split rules were 214 and 203 for the M4 / RTX 3090 pair
and 150 and 148 for the M4 / RTX 6000 pair. On Gemma 4 E4B the corresponding
counts were 248 and 235 for the RTX 3090 / RTX 6000 pair and 248 and 256 for
the M4 / RTX 3090 pair. Under the interpolated-quantile rule the counts for
the same four pairs were 217, 156, 251, and 249, respectively.}

\rev{Even without BF16 rounding, re-optimizing for the full check can make a
perturbation easier for the additional sketch check to detect. The joint
attack constrains the three full-check statistics, leaving the sketch
statistics unconstrained. With the split rule and the additional sketch
check, the count varies across salts from 91 to 181 on the Qwen3-8B mixed
pair and from 79 to 255 on the Qwen3-0.6B mixed pair. On the Qwen3-8B FP32
pair, the count stays at zero across all rules, counting conventions, and
salts. Across feasible submissions, no full-check statistic exceeded 0.9934
times its tolerance.}

\section{\rev{Honest Drift and the Harm Threshold}}
\label{app:honest-drift}

\harmrev{\noindent\textbf{Calibrating the harm threshold.}
For each model we used an honest FP32 run on the RTX 6000 as the
reference \(\mathbf{z}\) in \compactrev{Section~\ref{subsec:adversary}}. For
Qwen3-8B and Gemma 4 E4B we compared this reference with a three-device
pipeline in which the M4 and RTX 3090 ran their segments in BF16 and
the RTX 6000 ran the last segment in FP32. The resulting thresholds
were \(0.010984\) for Qwen3-8B and \(0.021438\) for Gemma 4 E4B. For
Qwen3-0.6B we compared the FP32 reference with an honest BF16 run of
the entire model on the M4, obtaining \(h_0=0.023303\).}

\harmrev{For Qwen3-8B and Gemma 4 E4B, we evaluated the output head in
float64, including Gemma's final soft-capping operation. For Qwen3-0.6B
we converted the two logit vectors to float64 before computing their
relative distance. Since all device pairs for a given model share one
threshold, the fraction of honest runs above \(h_0\) can vary from pair to pair, as
Table~\ref{tab:honest-drift} shows.}

\rev{\noindent\textbf{Where replay begins.} When we replay the last segment
from its recorded input, the provider and verifier start from the same
activation. When we replay the entire model from the prompt, differences
introduced in earlier segments can propagate to the last boundary. We
measured this effect on 200 Qwen3-8B evaluation prompts. The number of
prompts on which honest whole-model runs differed by more than \(h_0\) rose
from 0 in FP32 to 4 in mixed precision and 50 in BF16.}

\rev{On Qwen3-0.6B in mixed precision, switching from last-segment to
whole-model replay raised the number of honest shifts above \(h_0\) from 12
to 32 out of 520. We then examined how much room the wider tolerance left
for the joint full-check attack. Using the interpolated-quantile rule of
Appendix~\ref{app:thresholds} and requiring both the full check and the
combined sketch check at salt~0 to accept, we found that the number of
successful attacks rose from 234 to 329 of 520 prompts.}

\begin{table*}[!htbp]
	\centering
	\caption{\rev{Why \system uses each requirement. The first two rows
summarize experimental results. The remaining rows describe what a provider
could do if the protocol omitted the requirement.}}
	\label{tab:necessity}
	\small
	\setlength{\tabcolsep}{4pt}
	\begin{tabular}{@{}>{\raggedright\arraybackslash}p{0.17\linewidth}>{\raggedright\arraybackslash}p{0.25\linewidth}>{\raggedright\arraybackslash}p{0.38\linewidth}>{\raggedright\arraybackslash}p{0.12\linewidth}@{}}
		\toprule
		Requirement & \rev{Motivation} & \rev{Consequence of omitting the requirement} & Evidence \\
		\midrule
		R1 Compare the full activation
		& \rev{A linear sketch can leave changes unmeasured (Section~\ref{sec:blind}).}
		& \rev{On Qwen3-0.6B, detection rates for the draw-aware null-space attacks in Table~\ref{tab:sketch-aware} range from 1.0\% to 4.0\%. Even with sampling after commitment, harmful sparse changes pass the coordinate check on 232--258 of 260 Qwen3-8B prompts (Section~\ref{sec:attacks}).}
		& Measured \\
		R2 Use FP32 on both sides
		& \rev{Honest drift sets the tolerance needed for a full check (Section~\ref{sec:tolerance}).}
		& \rev{With BF16 on either device, harmful perturbations pass the full check on at least 152 of 260 prompts on Qwen3-8B and at least 246 of 260 on Gemma 4 E4B. With both devices in FP32 the count is zero on both models.}
		& Measured \\
		R3 Commit before the audit decision
		& \rev{The provider must commit without knowing which requests will be audited (Section~\ref{subsec:requirements}).}
		& \rev{A provider who learns the audit decision in time can restrict deviations to requests that will escape audit.}
		& \rev{Protocol argument} \\
		R4 Replay each segment from its recorded input
		& \rev{A downstream provider can compute faithfully on an altered input (Section~\ref{subsec:requirements}).}
		& \rev{Replaying only the last segment can leave an upstream deviation unchecked. Replaying from a different input can also implicate an honest downstream provider.}
		& \rev{Protocol argument} \\
		R5 Select audits independently of sketch checks
		& \rev{A harmful perturbation can pass a sketch check (Section~\ref{sec:attacks}).}
		& \rev{If a sketch alarm is the only trigger for an audit, a provider who evades the sketch check also avoids the full check.}
		& \rev{Protocol argument} \\
		\bottomrule
	\end{tabular}
\end{table*}

\rev{\noindent\textbf{What a small logit shift can change.} To see whether
the effect of whole-model replay persisted in FP32, we ran Qwen3-0.6B on the
RTX 6000 and replayed the entire model on the M4, both in FP32. In this
experiment we used \(h_0\) rounded to \(0.0233\). The largest shift we
obtained was \(2.4\times10^{-4}\), 43 times the largest honest FP32 shift
but only about \(1/99\) of \(h_0\). Consequently, none of the 520 prompts
met our success criterion. Had we set the harm threshold at \(10^{-4}\), the
same experiment would have yielded 301 successes.}

\rev{On 501 prompts the verifier accepted the perturbation. On two of these,
all 32 tokens of the continuation changed, even though the two honest FP32
runs agreed on the top token on all 520 prompts. On both prompts the two
leading logits differed by about \(4\times10^{-4}\), compared with a median
gap of 0.48. A shift far below \(h_0\) was enough to reverse their order.}

\rev{\noindent\textbf{FP32 replay of the last segment.} We observed a
similar distinction when we replayed only the last segment. On the FP32
pairs in Table~\ref{tab:main}, the joint full-check attack succeeded on 0 of
260 prompts on Gemma 4 E4B and 0 of 520 on Qwen3-0.6B. The largest shifts
were \(h_0/675\) on Gemma 4 E4B (M4 / RTX 3090) and \(h_0/134\) on
Qwen3-0.6B (M4 / RTX 6000).}

\rev{On Qwen3-0.6B, two of the 520 prompts again yielded different 32-token
continuations, with a gap below \(10^{-3}\) between the two leading logits
in each case. We generated these continuations in FP32 on an RTX 3090
standing in for the RTX 6000. On Qwen3-8B we observed no change in the
32-token continuation on any of 260 attacked prompts or between the two
honest FP32 runs on any of 520 prompts.}

\rev{\noindent\textbf{Measuring headroom.} Algorithm~\ref{alg:headroom}
shows how we compute the headroom of Section~\ref{subsec:headroom} for one
model and device pair. We use the first-order approximation to choose the
residual, then inject the residual at the last boundary and compute the
resulting logits. Each solved prompt contributes one observed shift relative
to \(h_0\), from which we obtain the maximum and median.}

\begin{algorithm}[!htbp]
\caption{Headroom of the joint full-check attack for one model and device
pair.}
\label{alg:headroom}
\begin{algorithmic}[1]
\Require evaluation prompts \(\mathcal{P}\), tolerances
\(\tau_1,\tau_2,\tau_3\), harm threshold \(h_0\)
\Ensure headroom, median ratio, number of solved prompts
		\State \rev{Initialize \(R\) as an empty list}
\ForAll{prompts \(x\in\mathcal{P}\)}
	\State Replay the last segment to obtain the verifier's activation
	\(\mathbf{H}\); the provider's honest activation is
	\(\mathbf{H}+\mathbf{E}_0\), with last-token logits \(\mathbf{z}\)
	\State \(\mathbf{u}\gets\) gradient of the gap \(\gamma\) with respect to
	the boundary activation
		\State \rev{Solve Eq.~\eqref{eq:full-attack} for entries of \(\mathbf{E}\)
		with nonzero gradient, using the \(0.99\,\tau_i\) limits in the equation.
		Keep the honest residual elsewhere and include it in all three statistics.}
	\If{no \(\mathbf{E}\) meets the budgets}
		\State \textbf{continue} \Comment{prompt is unsolved}
	\EndIf
	\State Inject \(\mathbf{H}+\mathbf{E}\) at the last boundary and compute the
	last-token logits \(\mathbf{z}'\) with the output head in float64
		\State \rev{Append \(\lVert\mathbf{z}'-\mathbf{z}\rVert_2\,/\,
		    (\lVert\mathbf{z}\rVert_2\,h_0)\) to \(R\)}
\EndFor
\State \Return \(\max R\), \(\operatorname{median}R\), \(\lvert R\rvert\)
\end{algorithmic}
\end{algorithm}

\section{Why Each Requirement Is Needed}
\label{app:necessity}

\rev{In Section~\ref{subsec:requirements} we derived five requirements for
\system. Table~\ref{tab:necessity} distinguishes the two that follow from
the measurements in Sections~\ref{sec:blind} through~\ref{sec:tolerance}
from the three that follow from the order of events in an audit. The
distinction matters in particular for R4. In
Section~\ref{subsec:eval-segment} we tested whether replaying an earlier
segment from its recorded input detects a perturbation at that boundary. We
did not measure how often the verifier would misattribute a deviation if it
used a different input, or how often colluding providers could evade
detection.}

\section{Memory per Segment}
\label{app:memory}

\begin{table}[!htbp]
	\centering
	\caption{\rev{Weight memory for Qwen3-8B. The two entries in each device
column indicate whether the weights fit in FP32 and BF16, respectively.}}
	\label{tab:app-memory}
	\scriptsize
	\setlength{\tabcolsep}{3.5pt}
	\begin{tabular}{@{}lrrrcc@{}}
		\toprule
		Segment & Layers & FP32 & BF16 & M4 & RTX 3090 \\
		\midrule
		1     & 0--11  & 11.75\,GB & 5.88\,GB  & yes / yes & yes / yes \\
		2     & 12--23 & 9.26\,GB  & 4.63\,GB  & yes / yes & yes / yes \\
		3     & 24--35 & 11.75\,GB & 5.88\,GB  & yes / yes & yes / yes \\
		Whole & 0--35  & 32.76\,GB & 16.38\,GB & no / no   & no / yes \\
		\bottomrule
	\end{tabular}
\end{table}

\begin{table*}[!t]
	\centering
	\caption{\rev{Sparse perturbations at the last boundary of Qwen3-0.6B. For
each choice of \(k\) and \(\rho\), we count the prompts out of 520 on which
the perturbation passes the full check and shifts the logits beyond
\(h_0\).}}
	\label{tab:app-sparse}
	\scriptsize
	\setlength{\tabcolsep}{5pt}
	\begin{tabular}{@{}llrrrrrrrr@{}}
		\toprule
		Pair and replay & \(k\) & 0.0005 & 0.001 & 0.0015 & 0.002 & 0.0025 & 0.003 & \(\ge\)0.005 \\
		\midrule
		Mixed, last segment  & 8      & 4 & 26  & 20  & 3   & 1   & 0   & 0 \\
		Mixed, last segment  & 64     & 5 & 209 & 201 & 40  & 2   & 0   & 0 \\
		Mixed, whole model   & 64     & 4 & 209 & 332 & 398 & 370 & 233 & 0 \\
		FP32, whole model    & 8, 64  & 0 & 0   & 0   & 0   & 0   & 0   & 0 \\
		\bottomrule
	\end{tabular}
\end{table*}

\rev{For a requester who replays one segment at a time, the relevant memory
requirement is the peak use of a single segment. Table~\ref{tab:app-memory}
gives the weight memory for each segment of Qwen3-8B and for the entire
model. Both the M4 and the RTX 3090 can hold the weights of any one segment
in FP32, although neither can hold the entire model in FP32. Of the two
devices, only the RTX 3090 can hold the entire model in BF16.}

\rev{To see how much memory remains once computation begins, we also
measured peak usage. The M4 has 16\,GiB (17.2\,GB) of unified memory, of
which the MPS backend recommends using at most 12.7\,GB for the GPU. Running
the third segment in FP32 already used 12.3\,GB at its peak. On the RTX
3090, which has 24\,GiB (25.8\,GB), the highest usage we observed was
22.3\,GB during decoding with a BF16 prefix and an FP32 third segment in the
same process. Each RTX 6000 on the shared server has 89.8\,GB, but the
amount available to us varied with other users' workloads.}

\section{\rev{Sparse Perturbations by Size}}
\label{app:sparse}

\rev{A sparse perturbation must be large enough to shift the logits beyond
\(h_0\), yet small enough to stay within the tolerance for the scaled
maximum entry. To see where both conditions hold, we varied the size of the
perturbation from Section~\ref{subsec:eval-sparse} at the last boundary. We
chose \(k=8\) or \(64\) coordinates in the last token's row and measured the
relative size \(\rho\) against the entire boundary activation. After the
first round of experiments, we pre-registered a finer grid below
\(\rho=0.005\) before running the additional experiments. We used a single
construction throughout, without tuning it to the full check.}

\rev{Table~\ref{tab:app-sparse} reports the results on Qwen3-0.6B. In mixed
precision the range of successful perturbations depends on where replay
begins. For example, at \(k=64\) and \(\rho=0.003\), no perturbation both
passed the full check and exceeded \(h_0\) when we replayed only the last
segment. With whole-model replay, the greater honest drift widened the
tolerance, and the count rose to 233 of 520. In FP32 the full check detected
every sparse perturbation we tested.}

\begin{table*}[!t]
	\centering
	\caption{\rev{Latency in EXO for 32-token requests, in ms. We report
baseline latency, median changes in request latency over 30 rounds with 95\%
bootstrap intervals, and processing times at the verifier. Audit times
exclude replay. The Qwen3-4B columns give the number of layers in each
segment.}}
	\label{tab:app-cost}
	\scriptsize
	\setlength{\tabcolsep}{4pt}
	\begin{tabular}{@{}lrrrr@{}}
		\toprule
		& Qwen3-0.6B, two devices & Qwen3-0.6B, three devices &
		Qwen3-4B, 1/3/32 & Qwen3-4B, 12/12/12 \\
		\midrule
		Baseline request latency & 851.6 & 1{,}556.3 & 1{,}657.9 & 2{,}149.4 \\
		Record once after prefill & \(-5.1\) [\(-34.5\), 15.6] & 1.7 [\(-18.8\), 43.7] & \(-3.4\) [\(-34.9\), 80.0] & \(-17.1\) [\(-51.6\), 78.8] \\
		Record at every decode step & 92.0 [52.4, 121.6] & 126.6 [100.9, 180.4] & 230.0 [161.0, 258.0] & 137.6 [93.2, 246.2] \\
		\quad relative to baseline & +10.8\% & +8.1\% & +13.9\% & +6.4\% \\
		Coordinate challenge, 64 values (request) & 25.2 [\(-18.1\), 46.3] & 0.0 [\(-28.3\), 32.9] & 29.3 [\(-18.6\), 59.6] & 32.4 [\(-21.9\), 95.8] \\
		Full-check audit (request) & 8.6 [\(-24.7\), 43.3] & \(-30.2\) [\(-65.8\), 35.3] & 20.3 [\(-5.0\), 51.3] & 22.8 [\(-32.0\), 70.1] \\
		Coordinate challenge (verifier time) & 52.4 & 56.0 & 16.9 & 16.8 \\
		Full-check audit (verifier time) & 165.9 & 165.5 & 58.1 & 56.1 \\
		\bottomrule
	\end{tabular}
\end{table*}

\rev{On Qwen3-8B we ran the same grid on all four device pairs. Of the 24
combinations of device pair, \(k\), and \(\rho\) with \(\rho\le0.0015\), 16
yielded at least one harmful perturbation that passed the full check. On the
FP32 pair, the verifier detected every perturbation on all 260 prompts at
every setting.}

\rev{To separate the effect on the logits from the verdict of the verifier,
consider only the harmful perturbations at \(k=64\) and \(\rho=0.001\). With
both devices in BF16, 10 of 104 harmful perturbations passed on the M4 / RTX
6000 pair and 86 of 107 passed on the M4 / RTX 3090 pair. On the mixed pair,
13 of 104 passed, compared with none of 104 on the FP32 pair.}

\rev{At every size \(\rho\ge0.005\) we tested, the full check detected every
perturbation across all pairs. Yet on Qwen3-8B the same construction evaded
the coordinate check and exceeded \(h_0\) on 232--258 of 260 prompts. The
projection check misses the change because the construction places it in the
null space of the fixed public matrix. The corresponding counts for the
combined sketch check were 233--258 on Qwen3-8B and at least 375 of 520 on
each of the three Qwen3-0.6B pairs. Even for the least favorable of five
salts, the Qwen3-0.6B count was at least 368.}

\section{\rev{Deployment Costs in EXO}}
\label{app:cost}

\rev{A challenge or audit takes time at the verifier even when the requester
sees no delay. To distinguish these costs, we timed each operation from both
perspectives. Table~\ref{tab:app-cost} extends the measurements in
Table~\ref{tab:cost} to include a coordinate challenge and two additional
ways of splitting Qwen3-4B across devices. The rows marked ``request'' give
the change in latency up to the last output token. Since challenges and
audits begin only after the requester receives that token, we would expect
little change in request latency. All eight bootstrap intervals for these
rows include zero.}

\rev{\noindent\textbf{Time at the verifier.} The verifier's processing time
excludes replay and is 7--22\,ms shorter than the round trip measured at the
first device. Across all four configurations, every one of the 528
challenges and audits returned the expected verdict. Over the same link, the
verifier took about one third as long on Qwen3-4B as on Qwen3-0.6B. We have
not identified the cause of this difference, so the timings do not establish
how verifier time scales with model size.}

\rev{\noindent\textbf{Comparing the pipelines.} We used the two-device
Qwen3-0.6B pipeline as our primary configuration. Baseline latency was
705\,ms higher on the three-device pipeline, but both the participating
devices and the assignment of layers changed. We therefore cannot attribute
the increase to the extra device alone. In an earlier run on the M4 without
a network, recording once after prefill added 1.9\,ms and recording every
decode step added 37.5\,ms.}

\rev{The two Qwen3-4B configurations differed in layer allocation, the
boundary we checked, and the time of day. We ran each configuration once,
and the intervals for recording at every decode step overlap too much to
rank the splits. Although no process outside our runs used the GPUs, three
rounds of the 12/12/12 split coincided with spikes in CPU use by system
processes on the M4. Excluding those rounds raises the estimated change in
request latency for a coordinate challenge from 32.4 to 58.2\,ms. We retain
all rounds in the table.}

\begin{table}[!t]
	\centering
	\caption{\rev{Prompt recovery from Qwen3-0.6B boundary activations on 200
prompts. Each gap is the difference in word overlap between matching and
mismatched prompts, with a 95\% block-bootstrap interval.}}
	\label{tab:app-exposure}
	\scriptsize
	\setlength{\tabcolsep}{2pt}
	\begin{tabular}{@{}lccc@{}}
		\toprule
		& Boundary 1 & Boundary 2 & Boundary 3 \\
		\midrule
		Gap, all words & \(-0.0061\) & \(+0.0064\) & \(+0.0291\) \\
		\quad 95\% interval & \([-.0084,-.0035]\) & \([+.0011,+.0119]\) & \([+.0203,+.0379]\) \\
		Gap, content words & \(0.0000\) & \(+0.0021\) & \(+0.0416\) \\
		\quad 95\% interval & \([0,0]\) & \([0,+.0049]\) & \([+.0319,+.0518]\) \\
		\midrule
		Prompts, \(\ge1\) content word & 0 / 200 & 3 / 200 & 69 / 200 \\
		Content-token recovery & 0.0\% & 0.2\% & 4.5\% \\
		\bottomrule
	\end{tabular}
\end{table}

\section{What Activations Reveal to Providers}
\label{app:confidentiality}

\rev{Even if the requester sends the prompt only to the first provider and
the verifier, later providers receive activations computed from that prompt.
To estimate how much a provider can recover without training a separate
model, we applied the output head of Qwen3-0.6B directly to the activation
at each of the three boundaries. We used this procedure, known as a logit
lens, on a separate set of 200 held-out prompts from an earlier
three-segment configuration. We stored the activations in FP32 and ran the
output head on a CPU in FP32.}

\rev{Some words in the decoded text could match the prompt simply because
they occur in many prompts. We therefore measured word overlap twice, first
with the prompt that produced the activation and then with a mismatched
prompt. Table~\ref{tab:app-exposure} reports the difference between these
scores for all words and for content words alone, with 95\% block-bootstrap
intervals.}

\rev{At the first boundary the logit lens recovered no content words. At the
second it recovered at least one content word from 3 of 200 prompts, and at
the last boundary the count rose to 69. Even at the last boundary, however,
the recovered words accounted for only 4.5\% of all content tokens.
Excluding 23 near-function words and 11 words from the prompt templates
reduced the fraction to about 2.5\%.}

\rev{These fractions give a lower bound on what a provider can learn. A low
recovery rate with the model's own output head offers little assurance about
what a provider could recover by optimizing over candidate prompts. Prior
work has recovered prompts with high fidelity from deep layers and even in
the presence of perturbation
defenses~\cite{qu2025prompt,dong2025depth,luo2025prompt,fan2026serversee}.}

\section{Ethical Considerations}
\label{sec:ethics}

\rev{Our experiments involved no human subjects. We used public or synthetic
prompts and conducted the attacks in our own experimental setup, with the
verifier and the inference pipeline under our control. We did not introduce
an adversarial provider into a third-party deployment or direct attacks at
services operated by others.}

\rev{The blind subspace arises from a choice that several published
verifiers make about which measurements to compare. For example, TOPLOC was
used to validate rollouts in the INTELLECT-2 training
run~\cite{primeintellect2025intellect2}. In
Section~\ref{subsec:blind-instances} we analyze which changes TOPLOC's
comparison can miss. We did not attack TOPLOC or the training run. Shi et
al.~\cite{shi2026hushup} have already studied attacks on TOPLOC and
Activation-DiFR that keep perturbations within the range of honest drift.}

\rev{We report the two sources of verification failure separately because
each calls for a different change in the verifier. Operators can examine
which changes leave their measurements unchanged and then measure how much
honest drift their devices introduce at the agreed precision. Our
experiments show how comparing full activations and using FP32 for both
execution and replay address these two concerns.}

\end{document}